\documentclass[11pt]{article}
\usepackage[T1]{fontenc}
\usepackage{lmodern}
\usepackage[margin=1in]{geometry}
\usepackage{amsmath,amssymb,amsthm,mathtools}
\usepackage[numbers,sort&compress]{natbib}
\usepackage[colorlinks=true,allcolors=blue]{hyperref}
\usepackage{microtype}
\usepackage{comment}
\usepackage{aliascnt}
\usepackage[capitalise,nameinlink,noabbrev]{cleveref}
\usepackage{booktabs}

\crefname{fact}{Fact}{Facts}
\Crefname{fact}{Fact}{Facts}
\newtheorem{theorem}{Theorem}[section]
\newaliascnt{lemma}{theorem}
\newtheorem{lemma}[lemma]{Lemma}
\aliascntresetthe{lemma}
\newaliascnt{proposition}{theorem}
\newtheorem{proposition}[proposition]{Proposition}
\aliascntresetthe{proposition}
\newaliascnt{corollary}{theorem}
\newtheorem{corollary}[corollary]{Corollary}
\aliascntresetthe{corollary}
\newaliascnt{fact}{theorem}
\newtheorem{fact}[fact]{Fact}
\aliascntresetthe{fact}
\theoremstyle{definition}
\newaliascnt{definition}{theorem}
\newtheorem{definition}[definition]{Definition}
\aliascntresetthe{definition}
\newaliascnt{problem}{theorem}
\newtheorem{problem}[problem]{Problem}
\aliascntresetthe{problem}
\crefname{problem}{Problem}{Problems}
\Crefname{problem}{Problem}{Problems}
\theoremstyle{remark}
\newaliascnt{remark}{theorem}

\aliascntresetthe{remark}
\numberwithin{equation}{section}
\DeclareMathOperator{\Tr}{Tr}
\DeclareMathOperator{\Var}{Var}
\DeclareMathOperator{\Cov}{Cov}
\DeclareMathOperator{\rank}{rank}
\DeclareMathOperator{\id}{id}
\DeclareMathOperator{\supp}{supp}
\newcommand{\E}{\mathbb E}
\newcommand{\Prob}{\mathrm{Pr}}
\newcommand{\C}{\mathbb C}
\newcommand{\cP}{\mathcal{P}}
\newcommand{\eps}{\varepsilon}
\newcommand{\HH}{H_{\rm q}^{2}}
\newcommand{\DB}{D_{\rm B}^{2}}
\newcommand{\td}{D_{\rm tr}}

\newcommand{\ket}[1]{\lvert #1\rangle}
\newcommand{\bra}[1]{\langle #1\rvert}
\newcommand{\norm}[1]{\left\lVert #1\right\rVert}
\newcommand{\abs}[1]{\lvert #1\rvert}

\title{Quantum and Classical Independence Testing 
in Hellinger Distance and Mutual Information}
\author{Pavel Svetlichnyy}

\begin{document}
\maketitle
{\renewcommand{\thefootnote}{}\footnotetext[0]{\texttt{psvetlichny7@gmail.com}}}

\begin{abstract}
We study the copy complexity of quantum independence
testing in squared Hellinger distance and mutual
information: given copies of an unknown bipartite
state $\rho_{AB}$, the goal is to decide whether the
state is a product state.
For subsystems $A$ and $B$ of dimensions
$d_A\geq d_B\geq 2$ and squared Hellinger
separation parameter $0<\eps_H\leq 1$, we prove
the optimal copy complexity
\[
\Theta\left(\min\left\{
\frac{d_A^{3/2}\sqrt{d_B}}{\eps_H},
\frac{d_Ad_B}{\eps_H^2}
\right\}\right).
\]
The lower bound holds against arbitrary
collective measurements.
For independence testing in mutual information,
we obtain the same complexity scaling, up to
polylogarithmic factors, with $\eps_H$ replaced
by the mutual information separation parameter
$\eps_{\mathrm{MI}}$.
We adapt our approach to the classical
setting, and construct an algorithm 
with sample complexity
\[
O\left(\min\left\{
\frac{d_A^{3/4}d_B^{1/4}}{\eps_H},
\frac{d_A^{2/3}d_B^{1/3}}{\eps_H^{4/3}}
\right\}\right)
\]
for independence testing in squared Hellinger distance. This removes 
logarithmic factors from the upper
bound of \citet{seyfried2025testing} and matches the lower bound
proved in that work within the range of its lower-bound construction.
\end{abstract}

\section{Introduction}

Quantum property testing is a form of hypothesis testing
in which, given independent copies of an unknown quantum
state, the task is to determine whether the state possesses
a certain property (the null hypothesis $H_0$) or is far
from possessing it (the alternative hypothesis $H_1$).
The central object of study is the copy complexity:
the number of copies required to
distinguish the two hypotheses with the required success probability,
provided a promise on their separation.
We denote the separation parameter by $\eps$ and will
often refer to it as error.

In this work, we study the problem of testing whether
two subsystems $A$ and $B$ of an unknown bipartite quantum
state $\rho_{AB}$ are independent, \emph{i.e.}, whether
\[
\rho_{AB}=\rho_A\otimes\rho_B.
\]
A tester may perform arbitrary collective measurements on the
supplied copies of the state.

We consider two variants of independence testing,
differing in how the correlations between the subsystems
are quantified: squared quantum Hellinger distance
from the product of marginals, and quantum mutual
information (MI).
We denote the two corresponding separation
parameters by $\eps_H$ and $\eps_{\mathrm{MI}}$,
respectively.
As shown by \citet{flammia2024qmi}, independence testing
in squared Hellinger distance can be used to test
independence in mutual information at a cost of a
logarithmic factor that
depends on the dimension of the larger subsystem and the inverse
of the separation parameter.

\begin{table}[t]
\centering
\small
\renewcommand{\arraystretch}{2.2}
\setlength{\tabcolsep}{6pt}
\begin{tabular}{@{}lcc@{}}
\toprule
Setting & Previous bounds & This work \\
\midrule
\shortstack[l]{Quantum MI\\($d_A=d_B=d$)}
&
$\displaystyle
\widetilde{O}\left(\frac{d^{5/2}}{\eps_{\mathrm{MI}}}\right)$ \citep{flammia2024qmi}
&
$\displaystyle
\widetilde{\Theta}\left(\frac{d^2}{\eps_{\mathrm{MI}}}\right)$
\\
($d_A \ge d_B$)
&
---
&
$\displaystyle
\tilde\Theta\left(\min\left\{
\frac{d_A^{3/2}d_B^{1/2}}{\eps_{\mathrm{MI}}},
\frac{d_A d_B}{\eps_{\mathrm{MI}}^2}
\right\}\right)$
\\
\midrule
\shortstack[l]{Quantum Hellinger\\($d_A\geq d_B$)}
&
---
&
$\displaystyle
\Theta\left(\min\left\{
\frac{d_A^{3/2}d_B^{1/2}}{\eps_H},
\frac{d_A d_B}{\eps_H^2}
\right\}\right)$
\\
\midrule
\shortstack[l]{Classical Hellinger\\($d_A\geq d_B$)}
&
$\displaystyle
\widetilde{\Theta}\left(\min\left\{
\frac{d_A^{3/4}d_B^{1/4}}{\eps_H},
\frac{d_A^{2/3}d_B^{1/3}}{\eps_H^{4/3}}
\right\}\right)$ {\citep{seyfried2025testing}}
&
$\displaystyle
\Theta\left(\min\left\{
\frac{d_A^{3/4}d_B^{1/4}}{\eps_H},
\frac{d_A^{2/3}d_B^{1/3}}{\eps_H^{4/3}}
\right\}\right)$
\\
\bottomrule
\end{tabular}
\caption{Comparison of our results and previous complexity bounds
for quantum independence testing with unrestricted collective
measurements and for classical independence testing.
The parameters $\eps_H$ and $\eps_{\mathrm{MI}}$ denote
the separation in squared Hellinger distance and mutual
information, respectively.
The notation $\widetilde{O}$ and $\widetilde{\Theta}$
suppresses polylogarithmic factors.
The classical optimality statement holds in the parameter
regime covered by the lower bound of
\citet{seyfried2025testing}.}
\label{tab:main-results}
\end{table}

\paragraph{Quantum independence testing.}
The starting point of our work is the algorithm of
\citet{flammia2024qmi}. The approach of that work combines tomography of
marginal states in Bures $\chi^2$-divergence with the robust
quantum state certification algorithm of
\citet{badescu2017certification}.
For two subsystems of equal dimension $d$, the algorithm
of \citet{flammia2024qmi} tests independence in QMI using
$\widetilde{O}(d^{5/2}/\eps_{\mathrm{MI}})$ copies of the
unknown state.

In the classical setting, \citet{seyfried2025testing}
obtained independence-testing bounds in squared Hellinger
distance and mutual information with a refined
dependence on the alphabet sizes of the subsystems
(see \cref{tab:main-results}). The algorithm is optimal
up to polylogarithmic factors. Their result identifies two
regimes, depending on the relation between the alphabet sizes
and the separation parameter.
In our work we prove the existence of a similar branching
into two regimes in the quantum setting.

More recently, \citet{seyfried2026adaptivity} studied
independence testing in fidelity and mutual information
in the quantum setting for the case of adaptive single-copy 
measurements. Root infidelity and squared quantum Hellinger distance
are equivalent up to constant factors.
Their fidelity tester uses
\[
\widetilde{O}\left(\min\left\{
\frac{d_A^{9/4}d_B^{3/4}}{\eps},
\frac{(d_A d_B)^{3/2}}{\eps^2}
\right\}\right)
\]
copies, where $\eps$ denotes the gap in $1-F$, with $F$
the root fidelity. Their algorithm learns approximate
spectral subspaces of the marginal states and performs
equivalence tests on the resulting subspaces. Our results 
were obtained independently of this recent work and concern
the setting with unrestricted collective measurements.

Building on recent advances in quantum state tomography
\citep{pelecanos2026keylwerner}, we refine the approach of
\citet{flammia2024qmi}.
We use the weighted quadratic form underlying Bures
$\chi^2$-certification \citep{badescu2017certification}
to construct a collective estimator in the form of a
quantum U-statistic.
We use regularized marginal estimates to determine the weights
of our statistic. Following \citet{yu2021sample}, we center it at
the true product of the marginals.
Consequently, the expectation of our statistic vanishes
under the null hypothesis independently of the accuracy
of the marginal estimates.

The main technical step is to control both the signal
and the variance of this statistic when the weights are
learned only approximately, without reliance on spectral
bucketing.
This allows us to reduce the cost of marginal learning
and obtain a sharp dependence on local dimensions.
In the second regime of larger separation parameters, we
forgo tomography of marginal states altogether and use
the unweighted quadratic statistic, as used for independence
testing in trace distance by \citet{yu2021sample}.

We provide a matching lower bound for our algorithm.
Inspired by the classical
hard instance of \citet{seyfried2025testing}, we construct
ensembles of quantum states in which correlations are introduced in
a randomly oriented subspace (the signal sector) and
concealed by an additional uncorrelated component
(the decoy sector).
The main difficulty in adapting the classical construction
to the quantum setting is in quantifying concealment of the
signal caused by the presence of the decoy sector.

To this end, using Schur--Weyl duality and Jucys--Murphy
operators, we establish an operator inequality for
Haar-averaged tensor products that quantifies the suppression
of the signal by the decoy sector.
Together with concentration of measure on the unitary group,
this allows us to control all orders of the perturbation
expansion and establish the hardness amplification quadratic
in the inverse of the relative signal mass.

The resulting indistinguishability bound applies to
our hard instance even though the averaged
null state need not be maximally mixed.

Together, our upper and lower bounds establish the
optimal copy complexity of quantum independence testing
in squared Hellinger distance:
\[
\Theta\left(\min\left\{
\frac{d_A^{3/2}\sqrt{d_B}}{\eps_H},
\frac{d_A d_B}{\eps_H^2}
\right\}\right),
\]
for arbitrary local dimensions $d_A\geq d_B\geq 2$
and $0<\eps_H\leq 1$.
The crossover between the two regimes occurs at $\eps_H=\sqrt{d_B/d_A}$.
In particular, for two subsystems of equal dimension
$d_A=d_B=d$, the copy complexity is
$\Theta(d^2/\eps_H)$.

The reduction of \citet{flammia2024qmi}
establishes the copy complexity of quantum
mutual information testing up to logarithmic factors:
\[
\widetilde{\Theta}\left(\min\left\{
\frac{d_A^{3/2}\sqrt{d_B}}{\eps_{\mathrm{MI}}},
\frac{d_A d_B}{\eps_{\mathrm{MI}}^2}
\right\}\right).
\]
The remaining gap between the upper and lower bounds
is polylogarithmic in the larger local dimension $d_A$
and the inverse of the separation parameter
$\eps_{\mathrm{MI}}$.

\paragraph{Classical independence testing.}
We revisit the squared-Hellinger problem studied by
\citet{seyfried2025testing}.
By specializing our quantum testing strategy to the
classical setting, we obtain an alternative independence
tester that avoids spectral bucketing and hence
does not incur additional logarithmic factors.

We retain from our quantum tester the construction of
the weighted quadratic statistic. However, we replace 
the marginal state estimator of \cite{pelecanos2026keylwerner} by
the classical add-one estimator, whose guarantees in
$\chi^2$ and KL divergence have been studied previously
\citep{kamath2015learning,bhattacharyya2021nearoptimal}.
Instead of requiring accurate estimates of the marginal
distributions, we exploit the inverse moments of the
add-one estimates to control the variance of the
weighted quadratic statistic.
The resulting algorithm removes
the logarithmic factors in the previous upper bound
(see \cref{tab:main-results}) and achieves
the optimal sample complexity in the parameter regime
covered by the lower bound of \citet{seyfried2025testing}.\footnote{Although
Theorem~6.1 of \citet{seyfried2025testing} states the
lower bound with $\widetilde{\Omega}$, Eq.~(148) of its
proof provides the bound with $\Omega$. We use the latter
in the parameter regime covered by their construction.}

As in the quantum setting, the corresponding upper bound
for independence testing in mutual information follows
by reduction to testing in squared Hellinger distance.

\paragraph{Comparison of two regimes
in classical and quantum settings.}
A common heuristic relating classical and quantum
property testing, motivated by parameter counting,
is that the dimension dependence of the quantum copy
complexity can be obtained by squaring the alphabet
sizes in the corresponding classical sample complexity.
Our results conform to this heuristic in the
high-precision regime, but the correspondence breaks
down in the moderate-error regime.

Since our classical and quantum testers are based
on the same statistical principle, their analyses
provide insight into the origin of this discrepancy.
In the moderate-error regime, in the quantum setting,
the cost of learning the marginal states favors switching
to the unweighted statistic.
In contrast, the explicit per-cell moment guarantees of
classical add-one estimators allow the learned
weights to remain useful even when the number of
samples is insufficient for accurate estimation of
the marginal distributions, since
the statistics of individual
empirical counts may be exploited to reduce the variance of the
weighted statistic.
This yields a more efficient testing strategy that
does not appear to have a direct quantum counterpart.

\paragraph{Related work.}
When one register is classical, independence reduces to equality
of conditional quantum states, studied by
\citet{fanizza2023testingidentity} for known label probabilities
under collective measurements.
For pure states, the two-copy product test achieves
dimension-independent copy complexity at a fixed overlap gap
\citep{harrow2013testingproduct}, with recent work completing its
soundness analysis and extending it to fully tolerant overlap
promises \citep{beckey2026producttest,bao2026tolerantproduct}.
Lower bounds have been established for unknown bipartitions and
under restrictions to single-copy or PPT measurements
\citep{jones2025productness,beckey2025singlecopyproduct,akresh2026pptproduct}.

Our testing strategy builds on quantum U-statistics
\citep{guta2010quantum}, recently studied by
\citet{dasgupta2026ustatistics}, who derive variance bounds and
apply them to Bures $\chi^2$ estimation with a known reference.
Related quadratic testing methods include Hilbert--Schmidt
equivalence testing under fixed single-copy measurements
\citep[Theorem~4.6]{wadhwa2026optimal}.
On the lower-bound side, randomized ensembles have been used
to establish collective copy complexity bounds for spectrum
testing and certification, separability testing, and spectrum
estimation and rank testing
\citep{odonnell2015spectrum,odonnell2026instanceoptimal,
badescu2020separability,fanizza2026spectrum}.

Classical independence testing has been extensively studied,
from early sublinear-sample algorithms
\citep{batu2001independence,levi2013collections}
to tight bounds in total variation
\citep{acharya2015optimal,diakonikolas2016approach}
and algorithms in the purified-query model
\citep{xiong2026efficient}.
Hellinger equivalence testing \citep{daskalakis2018distances}
provides a baseline for testing independence by comparison
with the product of the marginals.
Quadratic statistics are standard tools in closeness testing
\citep{chan2014closeness} and independence testing
\citep{berrett2021usp,gretton2007kernelindependence},
while add-one estimation has previously been used in
mutual-information testing \citep{bhattacharyya2021nearoptimal}.

The rest of the paper is organized as follows.
\Cref{sec:preliminaries} introduces the necessary definitions and formulae.
In \cref{sec:problem} we formally introduce the testing problems, and reduce quantum
mutual-information testing to squared Hellinger independence testing.
In \cref{sec:results} we state the main results. In
\cref{sec:overview,sec:discussion} we give a technical overview and
discuss the comparison between classical and quantum testing. In the
rest of the main text we provide rigorous proofs of the results.
In \cref{sec:upper} we prove the quantum upper bound.
In \cref{sec:classical} we extend the analysis to the classical case.
In \cref{sec:lower} we prove the quantum lower bound.
\cref{app:haar-signal-hardness,app:bounded-dimensions,app:constant-gap}
provide auxiliary lower-bound arguments that are not central to the
exposition.

\section{Preliminaries}\label{sec:preliminaries}
We denote the marginals of a bipartite state $\rho_{AB}$ as
$\rho_A=\Tr_B\rho_{AB}$ and $\rho_B=\Tr_A\rho_{AB}$.
We write $X\preceq Y$ when $Y-X$ is positive semidefinite (PSD).
For a matrix $X$, the trace norm, (unnormalized) Hilbert--Schmidt norm, 
and operator norm are denoted by $\norm X_1$, $\norm X_2$, and $\norm X_\infty$,
respectively. In particular,
\begin{equation}
\norm X_1=\Tr\sqrt{X^\dagger X},
\qquad
\norm X_2=\sqrt{\Tr(X^\dagger X)}.
\end{equation}

Throughout the paper the logarithms are natural.

\begin{definition}[Quantum relative entropy]
The quantum relative entropy of \citet{umegaki1962entropy} is defined as
\begin{equation}\label{eq:relative-entropy}
 D(\xi\Vert\zeta)=\Tr\xi(\log\xi-\log\zeta),
\end{equation}
where $S(\xi)=-\Tr(\xi\log\xi)$ is the von Neumann entropy. 
We use the conventions $0\log0=0$ and $D(\xi\Vert\zeta)=+\infty$ if
$\supp\xi\nsubseteq\supp\zeta$. 
\end{definition}
\begin{definition}[Quantum mutual information]
The quantum mutual information is
\begin{equation}\label{eq:mi}
 I(A:B)_\rho=S(\rho_A)+S(\rho_B)-S(\rho_{AB})
 =D(\rho\Vert\rho_A\otimes\rho_B).
\end{equation}
\end{definition}
Note that $\supp\rho\subseteq\supp\rho_A\otimes\supp\rho_B$ always holds, so
$I(A:B)_\rho=0$ if and only if $\rho=\rho_A\otimes\rho_B$.

\begin{definition}[Fidelity]
The (root) fidelity of density operators $\xi$ and $\zeta$ is
\begin{equation}
F(\xi,\zeta)=\norm{\sqrt\xi\sqrt\zeta}_1.
\end{equation}
\end{definition}

\begin{definition}[Bures distance]
The squared Bures distance between density operators $\xi$ and $\zeta$ is
\begin{equation}\label{eq:bures}
\DB(\xi,\zeta)=2(1-F(\xi,\zeta)).
\end{equation}
\end{definition}

\begin{definition}[Quantum Hellinger distance]
The squared quantum Hellinger distance between density operators
$\xi$ and $\zeta$ is
\begin{equation}\label{eq:hellinger}
\HH(\xi,\zeta)=\norm{\sqrt\xi-\sqrt\zeta}_2^2
=2-2\Tr(\sqrt\xi\sqrt\zeta).
\end{equation}
\end{definition}

\begin{definition}[Trace distance]
The trace distance between density operators $\xi$ and $\zeta$ is
\begin{equation}
\td(\xi,\zeta)=\tfrac12\norm{\xi-\zeta}_1.
\end{equation}
\end{definition}

\begin{fact}[Distance comparisons]
For any density operators $\xi$ and $\zeta$,
\begin{align}
\DB(\xi,\zeta)&\le\HH(\xi,\zeta)\le 2\DB(\xi,\zeta),
\label{eq:dist-comparison}\\
\HH(\xi,\zeta)&\le D(\xi\Vert\zeta),
\label{eq:relative-lower}\\
\DB(\xi,\zeta)&\le\norm{\xi-\zeta}_1.
\label{eq:bures-trace}
\end{align}
\end{fact}
The Bures--Hellinger comparison \eqref{eq:dist-comparison} 
follows from \citep{audenaert2008asymptotic}.
The relative-entropy bound \eqref{eq:relative-lower} follows from
\citep[Theorem~6]{audenaert2014comparisons}.
The Bures--trace bound \eqref{eq:bures-trace} comes from the 
Fuchs--van de Graaf inequality
\citep[Theorem 1]{fuchs2002cryptographic}.

\section{Problem statement}\label{sec:problem}

Let $A\cong\C^{d_A}$ and $B\cong\C^{d_B}$ be finite-dimensional
quantum systems. We assume without loss of generality that
$d_A\ge d_B\ge 2$.

We study the copy complexity of quantum independence testing.
Given copies of an unknown bipartite quantum state
$\rho=\rho_{AB}$, we wish to distinguish whether $\rho$ is a
product state, $\rho_{AB}=\rho_A\otimes\rho_B$, or exhibits
nontrivial correlations between $A$ and $B$.

We consider two variants of this problem, differing in
how the correlations are quantified.

\begin{problem}[Mutual information testing]\label{prob:qmi}
For $0<\eps_{\mathrm{MI}}\le 1$, the task is to distinguish
between
\begin{equation}\label{eq:qmi-promise}
\begin{aligned}
H_0 &: I(A:B)_\rho=0,\\
H_1 &: I(A:B)_\rho\ge\eps_{\mathrm{MI}}
\end{aligned}
\end{equation}
with success probability at least $2/3$.
Here $I(A:B)_\rho$ is the quantum mutual information
defined in \eqref{eq:mi}.
\end{problem}

Since
\[
I(A:B)_\rho
=D(\rho\Vert\rho_A\otimes\rho_B),
\]
the null hypothesis $H_0$ is equivalent to
$\rho=\rho_A\otimes\rho_B$.

\begin{problem}[Hellinger independence testing]\label{prob:hellinger}
For $0<\eps_H\le 1$, the task is to distinguish
between
\begin{equation}\label{eq:h-promise}
\begin{aligned}
H_0 &: \rho=\rho_A\otimes\rho_B,\\
H_1 &: \HH(\rho,\rho_A\otimes\rho_B)\ge\eps_H
\end{aligned}
\end{equation}
with success probability at least $2/3$.
Here $\HH$ denotes the squared quantum Hellinger distance
defined in \eqref{eq:hellinger}.
\end{problem}

Henceforth, we denote the product of the marginals of $\rho$ by
\begin{equation}\label{eq:product}
\sigma:=\rho_A\otimes\rho_B.
\end{equation}

\paragraph{Testing model and copy complexity.}
A tester receives $n$ independent copies of $\rho$ and must
decide between the two hypotheses with success probability
at least $2/3$ for every state satisfying the promise.

We allow arbitrary collective measurements on
$(A\otimes B)^{\otimes n}$, including adaptive sequential
measurements. Equivalently, we may specify a tester
by a two-outcome POVM $\{I-E_n,E_n\}$, where $E_n$
corresponds to rejection of the null hypothesis. We require
\begin{equation}\label{eq:testing-success}
\begin{aligned}
\Pr[\mathrm{reject}\mid H_0]&\le\tfrac13,\\
\Pr[\mathrm{accept}\mid H_1]&\le\tfrac13.
\end{aligned}
\end{equation}
Both inequalities are required to hold for every state
satisfying the corresponding hypothesis.
We study only the copy complexity of the problem
and impose no computational-efficiency requirements.

We denote the minimum required numbers of copies by
$N_{\rm MI}(d_A,d_B,\eps_{\mathrm{MI}})$ and
$N_H(d_A,d_B,\eps_H)$ for \cref{prob:qmi}
and \cref{prob:hellinger}, respectively.

\paragraph{Reduction to Hellinger independence testing.}
The two testing problems are closely related.
By \eqref{eq:relative-lower}, we have
\[
\HH(\rho,\sigma)\le I(A:B)_\rho.
\]
Conversely, Flammia and O'Donnell
\citep[Theorem 4.1]{flammia2024qmi} established that
\begin{equation}\label{eq:mi-h-comparison}
I(A:B)_\rho
\le C_{\rm FO}\,h\log\frac{ed_A}{h},
\qquad
h:=\HH(\rho,\sigma),
\end{equation}
for a universal constant $C_{\rm FO}>0$ and $0<h\le2$.
\footnote{The original theorem is stated for
$d_A=d_B$. The extension to $d_A\ge d_B$ follows by
embedding $B$ isometrically into a system of dimension $d_A$.
The case $h>1$, if needed, follows from the trivial bound
$I(A:B)_\rho\le 2\log d_B$.}

These inequalities imply the following reduction between
the testing problems.

\begin{proposition}[Reduction between testing problems]
\label{prop:mi-reduction}
There exists a universal constant $c_*>0$ such that,
for all $d_A\ge d_B\ge2$ and
$0<\eps_{\mathrm{MI}}\le1$, setting
\begin{equation}\label{eq:mi-gap-choice}
\eps_H=
c_*\frac{\eps_{\mathrm{MI}}}
{\log(ed_A/\eps_{\mathrm{MI}})}
\end{equation}
gives
\begin{equation}\label{eq:mi-testing-reduction}
N_H(d_A,d_B,\eps_{\mathrm{MI}})
\le
N_{\rm MI}(d_A,d_B,\eps_{\mathrm{MI}})
\le
N_H(d_A,d_B,\eps_H).
\end{equation}
\end{proposition}

\begin{proof}
The first inequality follows from
\[
\HH(\rho,\rho_A\otimes\rho_B)
\le I(A:B)_\rho.
\]
Indeed, every state satisfying the Hellinger alternative
at separation $\eps_{\mathrm{MI}}$ also satisfies the mutual
information alternative at the same separation.

For the second inequality, the upper comparison in
\eqref{eq:mi-h-comparison} implies, for a sufficiently
small universal constant $c_*$,
\[
I(A:B)_\rho\ge\eps_{\mathrm{MI}}
\quad\Longrightarrow\quad
\HH(\rho,\rho_A\otimes\rho_B)
\ge
c_*\frac{\eps_{\mathrm{MI}}}
{\log(ed_A/\eps_{\mathrm{MI}})}.
\]
Thus every mutual information alternative is also a
Hellinger alternative at the smaller gap $\eps_H$.
Since the null hypotheses for the two problems coincide,
a Hellinger tester at gap $\eps_H$ solves mutual
information testing with the same number of copies.
\end{proof}

Consequently, it suffices to establish upper and lower
bounds for Hellinger independence testing.
The lower bounds transfer directly to mutual information
testing, while the upper bounds transfer with at most
a squared logarithmic loss in copy complexity.
\section{Main results}\label{sec:results}

\subsection{Hellinger independence testing}

Our main result is the optimal copy complexity of
quantum Hellinger independence testing, up to universal
constant factors, for arbitrary local dimensions $d_A$ and $d_B$, and
all $0<\eps_H\le1$.

\begin{theorem}[Upper bound for Hellinger independence testing]
\label{thm:upper}
There exists a universal constant $C>0$ such that,
for all $d_A\ge d_B\ge2$ and $0<\eps_H\le1$,
\begin{equation}\label{eq:h-upper}
N_H(d_A,d_B,\eps_H)
\le
C\min\left\{
d_A^2+\frac{d_A^{3/2}\sqrt{d_B}}{\eps_H},
\frac{d_A d_B}{\eps_H^2}
\right\}.
\end{equation}
\end{theorem}

\begin{theorem}[Lower bound for Hellinger independence testing]
\label{thm:lower}
There exists a universal constant $c>0$ such that,
for every $d_A\ge d_B\ge2$ and $0<\eps_H\le1$,
there exist two ensembles $\cP_0$ and $\cP_1$ of bipartite quantum states, 
supported on states satisfying hypotheses $H_0$ and $H_1$, 
respectively, such that
distinguishing the ensembles under equal prior probabilities
with average success probability at least $2/3$ requires
\begin{equation}\label{eq:h-lower}
n \ge
c\min\left\{
\frac{d_A^{3/2}\sqrt{d_B}}{\eps_H},
\frac{d_A d_B}{\eps_H^2}
\right\}
\end{equation}
copies, even with arbitrary collective measurements.

A state is drawn once from the corresponding ensemble,
and the tester receives independent copies of that state.
Consequently, the same lower bound holds for
$N_H(d_A,d_B,\eps_H)$.
\end{theorem}

The two expressions in \eqref{eq:h-lower} coincide at
$\eps_H=\sqrt{d_B/d_A}$. For
$\eps_H\le\sqrt{d_B/d_A}$, we have
\[
d_A^2\le
\frac{d_A^{3/2}\sqrt{d_B}}{\eps_H},
\]
hence the additive term $d_A^2$ in \eqref{eq:h-upper}
can be absorbed. For larger $\eps_H$, the second
term in \eqref{eq:h-upper} has a matching bound.

Thus, the upper and lower bounds yield
the optimal copy complexity
\begin{equation}\label{eq:h-optimal}
N_H(d_A,d_B,\eps_H)
=
\Theta\left(
\min\left\{
\frac{d_A^{3/2}\sqrt{d_B}}{\eps_H},
\frac{d_A d_B}{\eps_H^2}
\right\}
\right).
\end{equation}

In particular, for balanced local dimensions
$d_A=d_B=d$, we obtain
\[
N_H(d,d,\eps_H)
=
\Theta\left(\frac{d^2}{\eps_H}\right).
\]

\subsection{Quantum mutual information testing}

Applying \cref{prop:mi-reduction} to \cref{thm:lower,thm:upper}
yields the following corollary.
\begin{corollary}[Quantum mutual information testing]
\label{cor:qmi}
For all $d_A\ge d_B\ge2$ and
$0<\eps_{\mathrm{MI}}\le1$, the copy complexity
of quantum mutual information testing satisfies
\begin{equation}\label{eq:mi-lower}
N_{\rm MI}(d_A,d_B,\eps_{\mathrm{MI}})
\ge
c\min\left\{
\frac{d_A^{3/2}\sqrt{d_B}}{\eps_{\mathrm{MI}}},
\frac{d_A d_B}{\eps_{\mathrm{MI}}^2}
\right\},
\end{equation}
and
\begin{equation}\label{eq:mi-upper}
N_{\rm MI}(d_A,d_B,\eps_{\mathrm{MI}})
\le C\min\bigg\{
\frac{d_A^{3/2}\sqrt{d_B}}{\eps_{\mathrm{MI}}}
\log\frac{ed_A}{\eps_{\mathrm{MI}}},
\frac{d_A d_B}{\eps_{\mathrm{MI}}^2}
\log^2\frac{ed_A}{\eps_{\mathrm{MI}}}
\bigg\},
\end{equation}
where $c,C>0$ are universal constants.
\end{corollary}

Thus the optimal copy complexity of quantum mutual
information testing is determined up to logarithmic
factors in the larger local dimension $d_A$ and the inverse 
of the promise gap $\eps_{\mathrm{MI}}$.

\subsection{Classical independence testing}

Our quantum testing strategy yields an improved
algorithm for classical independence testing,
removing the logarithmic overhead in the upper bound
of \citet{seyfried2025testing}.

For distributions $P$ and $Q$ on a common finite alphabet $\mathcal X$,
we denote the normalized squared Hellinger distance by
\[
h^2(P,Q)=\frac12\sum_{x\in\mathcal X}
\left(\sqrt{P(x)}-\sqrt{Q(x)}\right)^2.
\]
For diagonal embeddings of $P$ and $Q$, this convention gives
$\HH(P,Q)=2h^2(P,Q)$.
We obtain the following upper bound on the sample complexity.
\begin{theorem}[Classical independence testing]
\label{thm:classical-summary}
Let $P$ be an unknown probability distribution on
$[d_A]\times[d_B]$, where $d_A\ge d_B\ge2$.
For every $0<\eps_H\le1$, there exists a tester distinguishing
\[
H_0:P=P_A\otimes P_B,
\qquad
H_1:h^2(P,P_A\otimes P_B)\ge\eps_H
\]
with success probability at least $2/3$ using
\begin{equation}\label{eq:cl-rate-summary}
M_H(d_A,d_B,\eps_H)
=
O\left(
\min\left\{
\frac{d_A^{3/4}d_B^{1/4}}{\eps_H},
\frac{d_A^{2/3}d_B^{1/3}}{\eps_H^{4/3}}
\right\}
\right)
\end{equation}
independent samples from $P$.
\end{theorem}

The lower bound of \citet[Eq.~(148)]{seyfried2025testing} matches
\cref{thm:classical-summary} in the regime covered by their construction.

As in the quantum setting, the corresponding upper bound on the sample
complexity of classical mutual information testing follows by the
reduction to Hellinger independence testing.

\section{Technical overview}\label{sec:overview}

We outline the quantum upper bound, the classical tester,
and the quantum lower bound. Detailed proofs appear in
\cref{sec:upper,sec:classical,sec:lower}.

\subsection{Quantum independence tester}
\label{sec:overview-quantum-upper}

Recall that $\sigma=\rho_A\otimes\rho_B$, and denote
\[
\Delta=\rho-\sigma.
\]
Our objective is to construct an observable that can
detect $\Delta\neq 0$ whenever $\HH(\rho,\sigma)\ge\eps_H$.

We observe that, although $\sigma=\rho_A\otimes\rho_B$ is
unknown, we can prepare independent copies of it from copies
of $\rho$, as in \citep[Algorithm 5]{yu2021sample}.
Given two independent copies of $\rho$,
we retain subsystem $A$ from the first copy and subsystem
$B$ from the second, obtaining a copy of $\sigma$.

We divide $3n$ independent copies of $\rho$ into $n$ groups
of three copies each. From the $i$-th group, we prepare two
registers, $R_i$ and $S_i$, each isomorphic to $A\otimes B$.
The register $R_i$ contains the first copy of $\rho$, whereas
$S_i$ contains the state $\sigma$ obtained from the remaining
two copies as described above. Thus, the joint state of the
registers $(R_i,S_i)$ is $\rho\otimes\sigma$, and the joint
state of all $2n$ registers is
\[
\bigotimes_{i=1}^n
\left(\rho_{R_i}\otimes\sigma_{S_i}\right)
=
(\rho\otimes\sigma)^{\otimes n}.
\]
This will allow us to construct collective observables whose
expectation values are quadratic in $\Delta=\rho-\sigma$.

\paragraph{The weighted quadratic statistic.}
Recall that by \eqref{eq:dist-comparison},
\[
\DB(\rho,\sigma)
=
2-2\Tr\sqrt{\sqrt{\sigma}\rho\sqrt{\sigma}}
\asymp
\HH(\rho, \sigma)
\]
where the equivalence is up to constant factors.
We work with the Bures $\chi^2$-divergence, which upper-bounds the squared
Bures distance:
\[
\DB(\rho,\sigma)
\le \chi^2_{\rm B}(\rho\Vert\sigma).
\]
This divergence admits an expression quadratic in $\Delta$.
For a full-rank state $\sigma=\sum_i s_i\ket{i}\bra{i}$,
\begin{equation}\label{eq:overview-bures-chi}
\chi^2_{\rm B}(\rho\Vert\sigma)
=
\sum_{i,j}
\frac{2|\Delta_{ij}|^2}{s_i+s_j},
\end{equation}
where the matrix elements of $\Delta$ are taken in the
eigenbasis of $\sigma$.
Note that in our case $\supp\rho\subseteq\supp\sigma$,
so the quadratic form may be restricted to the support of
$\sigma$, on which $\sigma$ is full-rank.

Thus, distinguishing whether the Bures $\chi^2$-divergence
vanishes or is at least $\eps_H/2$ suffices for Hellinger
independence testing.

The algorithm of Flammia and O'Donnell~\citep{flammia2024qmi} learns 
an approximation to the product of the marginals
$\rho_A\otimes\rho_B$ to sufficiently high accuracy in
Bures $\chi^2$-divergence, and then applies the
quantum state certification algorithm
of~\cite{badescu2017certification}.

Similarly, we estimate the marginals of $\rho$ and construct
a quadratic statistic based on the Bures $\chi^2$-divergence
in \eqref{eq:overview-bures-chi}. However, we do not replace
$\sigma$ in $\Delta$ by its estimate, and use the estimated
marginals only to determine the weights of the quadratic
statistic. This allows us to estimate a quadratic functional
of the true difference $\Delta=\rho-\sigma$.
Consequently, the expectation of our estimator vanishes
under the null hypothesis independently of the estimation
error, allowing us to relax the accuracy requirements
on the marginal estimates.

More concretely, for a positive definite operator
$\tau=\sum_i t_i\ket{i}\bra{i}$, not necessarily normalized,
we define the weighted quadratic statistic
\begin{equation}\label{eq:overview-quantum-witness}
T_\tau
=
\Tr\left[\Delta\Omega_\tau^{-1}(\Delta)\right]
=
\sum_{i,j}
\frac{2|\Delta_{ij}|^2}{t_i+t_j},
\end{equation}
where
\[
\Omega_\tau(X)=\frac12(\tau X+X\tau)
\]
is the symmetric multiplication operator.
Here, the matrix elements of $\Delta$ are taken in the
eigenbasis of $\tau$. In particular, for $\tau=\sigma>0$,
we recover the Bures $\chi^2$-divergence
in \eqref{eq:overview-bures-chi}.

Our strategy is to construct a suitable weighting operator
$\tau$, estimate $T_\tau$ by measuring a collective observable,
and reject the null hypothesis if the measurement outcome
exceeds a prescribed threshold.

\paragraph{Collective observable.}
Suppose for now that the weighting operator $\tau$ is known.
Following the construction of the $\chi^2$-observable
in \citep[Definition 6.4]{badescu2017certification},
we define the weighted SWAP observable
\begin{equation}\label{eq:overview-weighted-swap}
X_\tau
=
\sum_{i,j}\frac{2}{t_i+t_j}
\ket{ij}\bra{ji},
\end{equation}
which satisfies
\[
\Tr[X_\tau(\Delta\otimes\Delta)]
=
T_\tau.
\]
Since
\[
\Delta\otimes\Delta
=
\rho\otimes\rho+\sigma\otimes\sigma
-\rho\otimes\sigma-\sigma\otimes\rho,
\]
we can estimate $T_\tau$ using the independently prepared
register pairs $(R_i,S_i)$.

For each pair of indices $i<j$, define the observable
\[
K_{ij}
=
X_\tau^{R_iR_j}
+
X_\tau^{S_iS_j}
-
X_\tau^{R_iS_j}
-
X_\tau^{S_iR_j},
\]
where the superscripts indicate the registers that
$X_\tau$ acts on. We then construct the collective observable
\begin{equation}\label{eq:overview-collective-observable}
Z=\frac{1}{\binom n2}\sum_{i<j}K_{ij}.
\end{equation}
By construction,
\[
\E[Z\mid\tau]=T_\tau,
\]
provided that $\tau$ is obtained independently of the
register pairs used in the measurement.

Under the null hypothesis, the expectation
of $Z$ is identically zero, 
\[
\E[Z\mid\tau, H_0] = 0, 
\]
regardless of the choice of $\tau$.
Thus errors in the estimation of $\sigma$ do not introduce a 
bias under the null hypothesis.

\paragraph{Learning the weights.}
It remains to construct a suitable weighting operator $\tau$.
Since our statistic is motivated by the Bures $\chi^2$-divergence
in \eqref{eq:overview-bures-chi}, a natural choice for $\tau$
is a suitably regularized approximation of $\sigma$.

We denote $m$ the number of copies used to estimate each
marginal, and $n$ the number of register pairs used to measure
the collective observable $Z$.
We will specify both parameters further.

We allocate two independent batches of $m$ copies of $\rho$,
which we use to estimate the marginals $\rho_A$ and $\rho_B$.
We employ the tomography algorithm of
Pelecanos, Spilecki, Tang, and Wright
\citep{pelecanos2026keylwerner}, which provides the following
directional estimation guarantee.

\begin{proposition}[{\cite[Theorem 4.8]
{pelecanos2026keylwerner}}]
\label{prop:overview-directional}
Given $m$ copies of an unknown quantum state $\xi$ on $\C^d$,
there exists a tomography algorithm that outputs a Hermitian
estimate $\widehat{\xi}$ satisfying, with probability
at least $0.99$,
\begin{equation}\label{eq:overview-directional}
\left|\bra{w}(\widehat{\xi}-\xi)\ket{w}\right|
\le
C_*\sqrt{\frac dm
\left(\bra{w}\xi\ket{w}+\frac dm\right)}
\end{equation}
simultaneously for all unit vectors $\ket{w}\in\C^d$,
where $C_*>0$ is a universal constant.
\end{proposition}

A crucial feature of this guarantee is that the
estimation error in a given direction depends on the
weight of the state in it.
By Young's inequality, \eqref{eq:overview-directional}
implies
\[
\frac12\xi-K\frac dm I
\preceq
\widehat{\xi}
\preceq
\frac32\xi+K\frac dm I,
\]
for a sufficiently large universal constant $K$.

Let $\widehat{\rho}_A$ and $\widehat{\rho}_B$ be the
resulting estimates of the marginals. We define the regularized
operators
\[
\tau_A=\widehat{\rho}_A+K\frac{d_A}{m}I_A,
\qquad
\tau_B=\widehat{\rho}_B+K\frac{d_B}{m}I_B,
\]
which are guaranteed to be positive semidefinite on the
successful estimation event. If either operator is not
positive semidefinite, the algorithm aborts.
Otherwise, we construct the weighting operator
\begin{equation}\label{eq:overview-product-weight}
\tau=\tau_A\otimes\tau_B+\frac1n I_{A\otimes B}.
\end{equation}
The additional spectral floor $1/n$
ensures that $\tau$ is invertible and bounds the largest
weights in \eqref{eq:overview-weighted-swap}. This will allow
us to control the variance of the collective observable $Z$.

The directional estimation guarantee \eqref{eq:overview-directional}
implies the following operator inequalities for $\tau$.

\begin{proposition}
\label{prop:overview-learned-weights}
Let $\tau$ be constructed as in
\eqref{eq:overview-product-weight}.
With probability at least $0.98$, there exists a positive
semidefinite operator $R$ such that
\begin{equation}\label{eq:overview-weight-sandwich}
c\tau-R\preceq\sigma\preceq C\tau,
\qquad
\tau\succeq\frac1n I_{A\otimes B},
\end{equation}
where $c,C>0$ are universal constants, and
\begin{equation}\label{eq:overview-trace-defect}
\Tr R=
O\left(
\frac{d_A^2+d_B^2}{m}
+
\frac{d_A^2d_B^2}{m^2}
+
\frac{d_Ad_B}{n}
\right).
\end{equation}
\end{proposition}

The proposition follows by combining the operator
inequalities for the regularized marginal estimates
under tensor products.
Taking $m\ge d_B^2$ simplifies the bound on $\Tr R$ to
\begin{equation}\label{eq:overview-trace-defect-simple}
\Tr R=
O\left(
\frac{d_A^2}{m}
+
\frac{d_Ad_B}{n}
\right).
\end{equation}

The upper and the lower bounds on $\sigma$ in
\eqref{eq:overview-weight-sandwich} serve different purposes.
The upper bound allows us to control the variance of $Z$,
whereas the lower bound allows us to relate the expectation
of $Z$ to the Hellinger distance between $\rho$ and $\sigma$.

\paragraph{Variance of the collective observable.}
We establish the following bounds on the expectation
and variance of the collective observable $Z$.

\begin{proposition}
\label{prop:overview-variance}
Let $n\ge2$ and let $\tau$ be a positive definite weighting
operator. Suppose that
\[
\sigma\preceq C\tau,
\qquad
\tau\succeq\frac1n I_{A\otimes B},
\]
for a universal constant $C>0$.
Then the collective observable $Z$ defined in
\eqref{eq:overview-collective-observable} satisfies
\begin{align}
\E[Z\mid\tau]&=T_\tau,\\
\Var(Z\mid\tau)
&=
O\left(
\frac{d_A^2d_B^2}{n^2}
+
\frac{d_Ad_B}{n}T_\tau
+
\frac{T_\tau^{3/2}}{\sqrt n}
\right).
\label{eq:overview-quantum-variance}
\end{align}
\end{proposition}
The bound on the variance is obtained from the
analysis of the contributions of pairs of terms
$K_{ij}$ that act on identical, overlapping, or disjoint
sets of register pairs in the expansion of $Z^2$.

Under the null hypothesis, $T_\tau=0$, and hence
the standard deviation of $Z$ is at most
$O(d_Ad_B/n)$.
On the other hand, whenever $T_\tau\ge Ld_Ad_B/n$,
\eqref{eq:overview-quantum-variance} implies
\[
\frac{\Var(Z\mid\tau)}{T_\tau^2}
=
O\left(
\frac1{L^2}+\frac1L+\frac1{\sqrt{Ld_Ad_B}}
\right).
\]
Thus, by Chebyshev's inequality, for a sufficiently
large universal constant $L$, we can distinguish between
\begin{equation}\label{eq:overview-detection-threshold}
T_\tau=0
\qquad\text{and}\qquad
T_\tau\ge L\frac{d_Ad_B}{n}
\end{equation}
with constant error probability, by rejecting the null
hypothesis whenever $Z>Ld_Ad_B/(2n)$.

It remains to determine the values of $m$ and $n$
for which the Hellinger separation promise
$\HH(\rho,\sigma)\ge\eps_H$ implies
$T_\tau\ge Ld_Ad_B/n$.

\paragraph{Relating the weighted statistic to Hellinger distance.}
To relate the expectation of our collective observable to the
Hellinger distance, we establish a robust extension of the
comparison between the squared Bures distance and the
Bures $\chi^2$-divergence.

\begin{proposition}
\label{prop:overview-robust-comparison}
Let $\rho$ and $\sigma$ be quantum states, and let $\tau \succ 0$
be a positive definite operator. Suppose that
\[
\sigma\succeq c\tau-R
\]
for some $c>0$ and $R\succeq0$. Then
\begin{equation}\label{eq:overview-robust-comparison}
\DB(\rho,\sigma)
\le
\frac{2}{c}T_\tau
+
\sqrt{\frac{2\Tr R}{c}T_\tau},
\end{equation}
where
\[
T_\tau
=
\Tr\left[
(\rho-\sigma)\Omega_\tau^{-1}(\rho-\sigma)
\right].
\]
\end{proposition}

The proof relies on the variational representation of the squared Bures
distance,
\[
\DB(\rho,\sigma)
=
\sup_{\{M_x\}_x}
\sum_x
\left(
\sqrt{\Tr(M_x\rho)}
-
\sqrt{\Tr(M_x\sigma)}
\right)^2,
\]
where the supremum is taken over all POVMs. The trace defect $\Tr R$
controls the contribution from measurement outcomes
for which the learned weight is substantially larger
than the true probability.

Applying \cref{prop:overview-robust-comparison} to the
weighting operator $\tau$ constructed in
\eqref{eq:overview-product-weight}, and using
\eqref{eq:overview-trace-defect-simple} and
\eqref{eq:dist-comparison}, we obtain
\begin{equation}\label{eq:overview-signal-comparison}
\HH(\rho,\sigma)
=
O\left(
T_\tau+
\sqrt{
\left(
\frac{d_A^2}{m}+\frac{d_Ad_B}{n}
\right)T_\tau
}
\right).
\end{equation}

Suppose that $T_\tau<Ld_Ad_B/n$, so that the witness
is below the detection threshold.
Then \eqref{eq:overview-signal-comparison} implies
\begin{align}
\HH(\rho,\sigma)
&=
O\left(
\frac{d_Ad_B}{n}
+
\sqrt{
\left(
\frac{d_A^2}{m}+\frac{d_Ad_B}{n}
\right)
\frac{d_Ad_B}{n}
}
\right)
\nonumber\\
&=
O\left(
\frac{d_Ad_B}{n}
+
\sqrt{\frac{d_A^3d_B}{mn}}
\right).
\label{eq:overview-budget-tradeoff}
\end{align}

Consequently, to ensure that
$\HH(\rho,\sigma)\ge\eps_H$ implies that the witness
exceeds the detection threshold, it suffices to choose
$m$ and $n$ satisfying
\begin{equation}\label{eq:overview-budget-conditions}
m\ge d_A^2,
\qquad
n\ge C_1\frac{d_Ad_B}{\eps_H},
\qquad
mn\ge C_2\frac{d_A^3d_B}{\eps_H^2},
\end{equation}
for sufficiently large universal constants $C_1,C_2>0$.

\paragraph{Copy complexity.}
The algorithm uses $2m$ copies of $\rho$ to estimate
the marginals and $3n$ copies to measure $Z$.

Since $d_A\ge d_B$, all three constraints in
\eqref{eq:overview-budget-conditions} are satisfied by
\begin{equation}\label{eq:overview-budget-choice}
m=n=
\left\lceil
C\left(
d_A^2+
\frac{d_A^{3/2}\sqrt{d_B}}{\eps_H}
\right)
\right\rceil
\end{equation}
for a sufficiently large universal constant $C$.

The probabilities of unsuccessful marginal estimation
and incorrect decision based on the collective measurement
can be made sufficiently small by universal
constant adjustment. Thus, we obtain a tester with success
probability at least $2/3$ that uses
\[
N_H(d_A,d_B,\eps_H)
=
O\left(
d_A^2+
\frac{d_A^{3/2}\sqrt{d_B}}{\eps_H}
\right)
\]
copies of $\rho$.

\paragraph{The unweighted tester.}
We construct a simpler tester
that does not require tomography of marginals.
Setting $\tau=I_{AB}$, the observable $X_\tau$
reduces to the SWAP operator, and the
corresponding quadratic statistic becomes
\[
T_I=\norm{\rho-\sigma}_2^2.
\]
We recover the independence tester of~\cite{yu2021sample},
based on Hilbert--Schmidt distance estimation
of~\cite{badescu2017certification}.
In this case, the collective observable satisfies \cite{yu2021sample}
\[
\E[Z]=T_I,
\qquad
\Var(Z)=O\left(\frac1{n^2}+\frac{T_I}{n}\right).
\]
It suffices to ensure $T_I\ge L'/n$
under the alternative hypothesis, for a sufficiently
large universal constant $L'$.

Since
\[
\HH(\rho,\sigma)
\le 2\norm{\rho-\sigma}_1
\le 2\sqrt{d_Ad_B}\norm{\rho-\sigma}_2,
\]
the alternative hypothesis implies
\[
T_I\ge\frac{\eps_H^2}{4d_Ad_B}.
\]
This gives a tester using 
\[
N_H(d_A,d_B,\eps_H) = O(d_Ad_B/\eps_H^2)
\]
copies of $\rho$.

Selecting the best of the two testers we establish
the upper bound in \cref{thm:upper}.

\subsection{Classical independence testing}
\label{sec:overview-classical}

The classical independence tester is obtained by specializing
the quantum testing strategy to the classical setting.
We retain the construction of the weighted quadratic
statistic and its U-statistic estimator. The main difference
lies in how we learn the weights: instead of marginal
tomography, we use add-one estimators of the marginal
distributions, which admit explicit moment guarantees.
Our algorithm avoids the bucketing used in
\citet{seyfried2025testing} and incurs no additional
logarithmic factors in the squared-Hellinger
testing complexity.

Let $P$ be an unknown probability distribution on
$[d_A]\times[d_B]$, with $d_A\ge d_B$.
We denote its marginal probabilities by $p_i$ and $q_j$,
and write
\[
Q_{ij}=p_iq_j,
\qquad
\Delta_{ij}=P_{ij}-Q_{ij}.
\]
As in the quantum setting, although $Q$ is unknown, we can
generate independent samples from it by combining coordinates
of independent samples from $P$.

\paragraph{Weighted quadratic statistic.}
For diagonal states, the quantum weighted quadratic
statistic \eqref{eq:overview-quantum-witness} reduces
to the classical statistic
\begin{equation}\label{eq:overview-classical-witness}
W=\sum_{i,j}\frac{\Delta_{ij}^2}{\tau_{ij}},
\end{equation}
where $\tau_{ij}>0$ is the learned reference.
Choosing $\tau=Q$ and restricting to its support
recovers the classical $\chi^2$-divergence
$\chi^2(P\Vert Q)$.

The classical counterpart of the weighted SWAP
observable is the kernel
\[
X_\tau(x,y)=\frac{\mathbf{1}\{x=y\}}{\tau_x},
\qquad x,y\in[d_A]\times[d_B].
\]
We generate $n$ independent pairs of samples
\[
(U_r,V_r)\sim P\otimes Q,
\qquad r\in[n],
\]
using three independent samples from $P$ per pair,
and define, analogously to the quantum case,
\[
\begin{aligned}
K_{rs}=X_\tau(U_r,U_s)
          +X_\tau(V_r,V_s)
         -X_\tau(U_r,V_s)
          -X_\tau(V_r,U_s).
\end{aligned}
\]
Our estimator is the second-order U-statistic
\begin{equation}\label{eq:overview-classical-statistic}
\widehat W=
\frac{1}{\binom n2}\sum_{r<s}K_{rs}.
\end{equation}
As in the quantum case, the learned reference $\tau$
determines only the weights of the statistic, while
the centering is performed with respect to the true
product distribution $Q$.

\paragraph{Learning the weights.}
We construct the weights using add-one (Laplace) estimators of the
marginals \citep{kamath2015learning,canonne2023concentration}.
Related flattening techniques were used in
distribution testing \citep{acharya2015optimal,diakonikolas2016approach}.

We use two independent batches of $m$ samples each
to estimate the marginal distributions.
Let $N_i$ and $M_j$ denote the corresponding marginal
counts, and define
\[
u_i=\frac{N_i+1}{m},
\qquad
v_j=\frac{M_j+1}{m}.
\]
As in the quantum setting, we introduce a spectral floor
and construct the regularized reference
\begin{equation}\label{eq:overview-classical-product-weight}
\tau_{ij}
=
u_iv_j+s,
\qquad
s=\frac{1}{md_B}.
\end{equation}
The floor controls the largest inverse weights,
while introducing a total additional mass
$d_Ad_Bs=d_A/m$, of the same order as the mass
introduced by the add-one regularization.
The reference $\tau$ need not be normalized.

Unlike in the quantum setting, where we rely on
operator inequalities for the learned reference,
here we can exploit explicit moment bounds for
the marginal counts.

\begin{proposition}
\label{prop:overview-classical-weights}
Suppose that $m\ge d_B$.
With probability at least $0.99$ over the marginal samples,
the learned reference satisfies
\begin{equation}\label{eq:weights-guarantee-overview}
\sum_{i,j}\frac{Q_{ij}^2}{\tau_{ij}^2}
=
O\left(d_B\min\{d_A,m\}\right).
\end{equation}
Moreover, if $h^2(P,Q)\ge\eps_H$, then, with
probability at least $0.99$,
\begin{equation}\label{eq:statistic-guarantee-overview}
W
=
\Omega\left(
\frac{\eps_H^2}{\eps_H+d_A/m}
\right).
\end{equation}
\end{proposition}

The first guarantee \eqref{eq:weights-guarantee-overview} follows 
from the independence of the two marginal estimation batches and the
inverse-moment bound
\[
\E\left[
\frac{m^2p^2}{(N+1)^2}
\right]
=
O\left(\min\{1,m^2p^2\}\right),
\qquad
N\sim\operatorname{Bin}(m,p).
\]
Summing over the coordinates of a marginal distribution
on $d$ symbols gives
\[
\E\sum_i\frac{p_i^2}{u_i^2}
=
O\left(\min\{d,m\}\right).
\]
Thus, the aggregate inverse-moment bound improves
when the number of samples is smaller than the
alphabet size.

The second guarantee \eqref{eq:statistic-guarantee-overview}
quantifies the loss in separation caused by learning
and regularizing the weights.
For the ideal reference $\tau=Q$, the weighted statistic
reduces to the $\chi^2$-divergence, which dominates
the squared Hellinger distance.
Although add-one regularization and the spectral floor
introduce an upward bias in the learned reference,
we can control this bias in aggregate:
\[
\E[\tau_{ij}]\ge Q_{ij},
\qquad
\sum_{i,j}(\E[\tau_{ij}]-Q_{ij})=O(d_A/m).
\]
Combined with a Cauchy--Schwarz argument, this aggregate
control yields \eqref{eq:statistic-guarantee-overview},
even when the individual marginal probabilities
are poorly estimated.

Together, the two guarantees allow us to trade off
the variance of the estimator against the separation
of the statistic by varying the number of marginal
samples.
Our quantum analysis does not provide analogous
inverse-moment guarantees for the learned weights
in the undersampled regime, preventing us from
exploiting the same trade-off in the quantum setting.

\paragraph{Expectation and variance.}
As in the quantum setting, the variance of the
estimator is analyzed according to the overlap
between pairs of sample indices.
In particular, the contributions from pairs sharing
exactly one index vanish under the null hypothesis.

\begin{proposition}[Expectation and variance of the estimator]
\label{prop:overview-classical-variance}
Suppose that the reference $\tau$ is constructed
independently of the samples used to compute $\widehat W$.
Conditioned on $\tau$, we have
\begin{equation}\label{eq:overview-classical-mean}
\E[\widehat W]=W,
\end{equation}
and
\begin{equation}\label{eq:overview-classical-variance}
\Var(\widehat W) \le
\frac{2}{n(n-1)}
\sum_{i,j}
\frac{(P_{ij}+Q_{ij})^2}{\tau_{ij}^2}
+
\frac4n
\sum_{i,j}
\frac{(P_{ij}+Q_{ij})\Delta_{ij}^2}{\tau_{ij}^2}.
\end{equation}
\end{proposition}

\paragraph{Detection and sample complexity.}
Let
\[
L_m=d_B\min\{d_A,m\}.
\]
Combining the variance bound with the first guarantee
in \cref{prop:overview-classical-weights} and the
spectral floor $\tau_{ij}\ge s$, and setting
$n=m$ and $s=1/(md_B)$, we obtain, with
high constant probability over the choice of $\tau$,
\[
\Var(\widehat W)
=
O\left(
\frac{L_m}{m^2}
+
\frac{\sqrt{L_m}\,W}{m}
+
\sqrt{\frac{d_B}{m}}W^{3/2}
\right),
\]
where we used $m\ge d_B$, which implies
$\sqrt{L_m}\ge d_B$.

By Chebyshev's inequality, the estimator distinguishes
between
\[
W=0
\qquad\text{and}\qquad
W\ge C\frac{\sqrt{L_m}}{m}
\]
with small constant error probability, for a
sufficiently large universal constant $C$.

Combining this detection threshold with the second
guarantee in \cref{prop:overview-classical-weights},
it suffices to choose $m$ such that
\begin{equation}
\label{eq:overview-classical-budget}
\frac{m\eps_H^2}{\eps_H+d_A/m}
\gtrsim
\sqrt{d_B\min\{d_A,m\}}.
\end{equation}
This condition is satisfied by taking
\[
m=\Theta\left(
\min\left\{
\frac{d_A^{3/4}d_B^{1/4}}{\eps_H},
\frac{d_A^{2/3}d_B^{1/3}}{\eps_H^{4/3}}
\right\}
\right).
\]
Since the algorithm uses $2m$ samples to learn
the weights and $3n$ samples to estimate the
statistic, this establishes the upper bound in
\cref{thm:classical-summary}.

The two sample-complexity regimes arise from the
dependence of the aggregate inverse-moment bound
$L_m$ on the number of samples used to estimate
the marginals.
In the high-precision regime, $L_m$ saturates at
$d_Ad_B$, whereas in the moderate-error regime
it scales as $md_B$.

Unlike in the quantum setting, where we resort to
an unweighted statistic in the moderate-error regime
to avoid the cost of marginal tomography, the classical
add-one estimates provide useful weights even when
the number of samples is insufficient for accurate
marginal estimation.
Their inverse-moment guarantees allow us to reduce
the variance of the statistic without accurately
learning the reference distribution.

\subsection{Quantum lower bound}

We prove the quantum lower bound by constructing
ensembles of states that are difficult to distinguish,
even using arbitrary collective measurements.
We focus on the regime $d_A\ge d_0$ and $0<\eps_H\le\eps_{H,0}$, where
$d_0$ and $\eps_{H,0}<1$ are universal constants.
The remaining regimes are covered in \cref{app:bounded-dimensions}
and \cref{app:constant-gap}, respectively. 

Let $\mathcal P_0$ and $\mathcal P_1$ be ensembles
of states satisfying the null and alternative
hypotheses in \eqref{eq:h-promise}, respectively.
Drawing a state from an ensemble and providing
$n$ copies of it to the tester is equivalent to
providing the averaged state
\[
M_x^{(n)}
=
\mathbb E_{\rho\sim\mathcal P_x}
\bigl[\rho^{\otimes n}\bigr],
\qquad x\in\{0,1\}.
\]
The Holevo--Helstrom formula \eqref{eq:helstrom} establishes the
optimal average success probability under equal priors,
\[
p_{\mathrm{opt}} = \frac12 + \frac14\left\|M_1^{(n)}-M_0^{(n)}\right\|_1.
\]
To establish a lower bound, it suffices to construct ensembles
for which
\begin{equation}\label{eq:overview-indistinguishability}
\frac12\left\|M_1^{(n)}-M_0^{(n)}\right\|_1
<\frac13.
\end{equation}

\paragraph{Locally centered Haar signal.}
Our hard instance is motivated by the construction
of \citet{seyfried2025testing}.
We decompose the larger subsystem $A$ into three
orthogonal sectors
\begin{equation}\label{eq:overview-three-sectors}
A=\mathsf R\oplus\mathsf S\oplus\mathsf D,
\end{equation}
with respective dimensions $d_R$, $d_S$, and $d_D$,
all of order $\Theta(d_A)$.
We refer to these as the reference, signal, and
decoy sectors, respectively. The 
projectors $P_R$, $P_S$, and $P_D$ onto the sectors  
are public and are known to the tester.
The reference sector carries the residual probability
mass and plays no role in distinguishing the two
hypotheses. In fact, the projector onto $\mathsf{R}$ may be revealed
to the tester without affecting our lower bound.
The signal sector contains the correlations
distinguishing the two hypotheses. The
decoy sector serves to conceal the signal.

Choose sector probabilities $p_R$, $p_S$, and $p_D$
satisfying $p_R+p_S+p_D=1$, and define the local state
\[
\zeta_A
=
\frac{p_R}{d_R}P_R
+
\frac{p_S}{d_S}P_S
+
\frac{p_D}{d_D}P_D.
\]
The null ensemble is generated by Haar-random unitaries 
$U\in\mathrm U(A)$ by 
\begin{equation}\label{eq:overview-hard-null}
\rho_0(U)
=
(U\zeta_AU^\dagger)\otimes\frac{I_B}{d_B}.
\end{equation}
The Haar rotation conceals the locations of the 
sectors from the tester.

To construct the alternative ensemble, we plant
correlations in $\mathsf S\otimes B$ without
changing either of the marginals.
Let $G$ be a traceless Hermitian matrix on
$\mathsf S\otimes B$ with eigenvalues $\pm1$
of equal multiplicity.
Sample an independent Haar-random unitary
$V\in\mathrm U(\mathsf S\otimes B)$ and define
\[
G_V=VGV^\dagger.
\]
We project $G_V$ onto the locally traceless
subspace,
\begin{equation}\label{eq:overview-centered-signal}
H_V
=
G_V
-\Tr_B(G_V)\otimes\frac{I_B}{d_B}
-\frac{I_S}{d_S}\otimes\Tr_S(G_V).
\end{equation}
The resulting perturbation is locally centered:
\[
\Tr_B H_V=0,
\qquad
\Tr_S H_V=0.
\]
It can therefore introduce correlations between
the two subsystems without affecting their marginals.

We define the states of the alternative ensemble as
\begin{equation}\label{eq:overview-hard-alt}
\rho_1(U,V)
=
\rho_0(U)
+
\frac{p_St}{d_Sd_B}
(U\otimes I_B)H_V(U^\dagger\otimes I_B),
\end{equation}
where $H_V$ is extended by zero outside
$\mathsf S\otimes B$ and $t>0$ is a sufficiently
small universal constant ensuring positivity.

By local centering, the null and alternative states
have identical marginals:
\[
(\rho_1)_A=(\rho_0)_A,
\qquad
(\rho_1)_B=(\rho_0)_B=\frac{I_B}{d_B}.
\]
In particular,
\[
\rho_0(U)=\rho_1(U,V)_A \otimes \rho_1(U,V)_B.
\]
Distinguishing the hypotheses therefore amounts
to detecting the planted correlations.

Since the perturbation is confined to the signal
sector, the squared Hellinger distance satisfies
\[
\HH\bigl(\rho_0(U),\rho_1(U,V)\bigr)
=
\Theta(p_St^2),
\]
provided that $\Tr(H_V^2)=\Omega(d_Sd_B)$.
Haar concentration guarantees the latter condition
with high probability.
We therefore fix $t$ to be a sufficiently small
universal constant, choose $p_S=\Theta(\eps_H)$,
and condition the alternative ensemble on this
event to ensure that every alternative satisfies
the testing promise.

\paragraph{Hardness amplification by the decoys.}
Consider first the testing problem on the signal
sector alone. The goal is to distinguish the states
\[
\sigma_0 = \frac{I_{SB}}{d_Sd_B},
\qquad
\sigma_1(V) = \frac{I_{SB}+tH_V}{d_Sd_B}.
\]
They satisfy
\[
\HH(\sigma_0,\sigma_1(V))=\Theta(t^2)
\]
with high probability, but the orientation of the
perturbation is unknown to the tester.
The hardness of this testing problem is captured
by the following proposition.

\begin{proposition}[Hardness of Haar-random signal]
\label{prop:haar-signal-hardness}
There exists a universal constant $c>0$ such that
\[
\td\left(
\sigma_0^{\otimes J},
\mathbb E_V[\sigma_1(V)^{\otimes J}]
\right)
\le \frac16
\]
whenever
\[
J\le c\frac{d_Sd_B}{t^2}.
\]
\end{proposition}
We provide a proof in \cref{app:haar-signal-hardness} for completeness.

Were the rotation $U$ known to the tester, it could
project onto the signal sector, retaining a fraction
$p_S$ of the original copies on average.
The hardness of the Haar signal alone would therefore
yield a copy complexity lower bound of the order
\[
\frac{d_Sd_B}{p_St^2}
=
\Theta\left(\frac{d_Ad_B}{\eps_H}\right).
\]
The purpose of the decoy sector is to amplify
this hardness by concealing the signal subspace.

To understand the effect of the decoys, suppose
that we reveal the rotated reference projector
$UP_RU^\dagger$ to the tester, but not the individual
signal and decoy projectors.
Denote
\[
u=p_S+p_D,
\qquad
\theta=\frac{p_S}{u}.
\]
Out of $n$ original copies, the tester can then
retain approximately $nu$ copies belonging to
the combined signal--decoy subspace, each belonging
to the signal sector with probability $\theta$
and to the decoy sector otherwise.

Despite the orthogonality of their supports,
the signal and decoy states are indistinguishable
at the single-copy level.
Indeed, identifying the revealed combined subspace with
$\mathsf S\oplus\mathsf D$ and denoting the residual
Haar rotation within it again by $U$, we have
\[
\mathbb E_U\left[
U\frac{P_S}{d_S}U^\dagger
\right]
=
\mathbb E_U\left[
U\frac{P_D}{d_D}U^\dagger
\right]
=
\frac{I_{SD}}{d_S+d_D}.
\]

Let $\widetilde\rho_0(U)$ and
$\widetilde\rho_1(U,V)$ denote the normalized
null and alternative states on the combined
signal--decoy subspace.
They satisfy
\[
\widetilde\rho_1(U,V)
=
\widetilde\rho_0(U)+\theta t\widehat H_{U,V},
\]
where
\[
\widehat H_{U,V}
=
\frac{(U\otimes I_B)H_V(U^\dagger\otimes I_B)}
{d_Sd_B}.
\]
Expanding the $J$-copy alternative state gives
\[
\widetilde\rho_1(U,V)^{\otimes J}
=
\sum_{T\subseteq[J]}
(\theta t)^{|T|}
\widehat H_{U,V}^{\otimes T}
\otimes
\widetilde\rho_0(U)^{\otimes([J]\setminus T)},
\]
where $T$ specifies the positions of the
perturbation insertions.
Every term containing $k$ insertions carries
a factor $(\theta t)^k$, reflecting the fact
that all $k$ corresponding copies must belong
to the signal sector.

Moreover, local centering ensures that terms
associated with distinct subsets are orthogonal
on the $B$ registers. They are also orthogonal 
with respect to the quadratic form defining 
the chi-squared divergence.
In a chi-squared calculation, terms with $k$
insertions would therefore carry an explicit
factor $(\theta t)^{2k}$.
By analogy with \cref{prop:haar-signal-hardness},
this suggests that concealing the signal labels
effectively reduces the perturbation amplitude
from $t$ to $\theta t$, yielding a lower bound
of order
\[
\frac{d_Sd_B}{\theta^2t^2}
\]
on the number of retained copies.
This would constitute a quadratic amplification
in $1/\theta$, in contrast to the linear
amplification obtained if the signal labels
were revealed.

The difficulty is that the averaged null state
\[
\widetilde M_0^{(J)}
=
\mathbb E_U\left[
\widetilde\rho_0(U)^{\otimes J}
\right]
\]
depends on $\theta$ and is, in general, no longer
maximally mixed for $J>1$, since all copies share
the same hidden rotation $U$.

With our choice of parameters, however, whenever
$J\le c d_D^2$ for a sufficiently small universal
constant $c>0$, the typical Schur--Weyl sectors
on the $A$ registers correspond to Young diagrams
with at most $d_D/2$ rows.
To see why this is relevant, suppose that the tester
is given the Young diagram.
A diagram with more than $d_D$ rows would immediately
reveal the presence of signal copies, since such a
sector cannot arise from copies originating exclusively
from the $d_D$-dimensional decoy subspace.
In contrast, a diagram with at most $d_D/2$ rows
is far from exhausting the dimensions of the decoy
subspace and, in particular, is compatible with
all copies originating from it.

The main technical step of our lower bound is
to make this intuition quantitative.
We show that, within these typical Schur--Weyl
sectors, conditioning on a collective measurement
outcome can increase the probability that any
$k$ specified copies originate from the signal
sector by at most a constant factor per copy,
from $\theta^k$ to at most $(C\theta)^k$.
This ensures that the quadratic suppression in
$\theta$ suggested by the above calculation
persists despite the nontrivial structure of
the averaged null state.

The typical sectors carry all but an exponentially
small probability mass of both hypotheses.
By the gentle measurement lemma, removing the
restriction to these sectors incurs only an
exponentially small additive error in the
trace distance.

\begin{proposition}[Hardness amplification by decoys]
\label{prop:decoy-amplification}
Let
\[
\widetilde M_0^{(J)}
=
\mathbb E_U\left[
\widetilde\rho_0(U)^{\otimes J}
\right],
\qquad
\widetilde M_1^{(J)}
=
\mathbb E_{U,V}\left[
\widetilde\rho_1(U,V)^{\otimes J}
\right].
\]
For sufficiently small $\theta$ and a fixed
universal perturbation amplitude $t>0$, there
exists a universal constant $c>0$ such that
\[
\td\left(
\widetilde M_0^{(J)},
\widetilde M_1^{(J)}
\right)
\le \frac16
\]
whenever
\[
J
\le
c\min\left\{
d_A^2,\,
\frac{d_Ad_B}{\theta^2}
\right\}.
\]
\end{proposition}

Since the number of retained copies follows
a binomial distribution with mean $nu$,
\cref{prop:decoy-amplification}, together with
conditioning on the Hellinger separation,
implies the indistinguishability condition
\eqref{eq:overview-indistinguishability}
whenever
\begin{equation}\label{eq:overview-lower-mechanism}
n
\le
\frac{c}{u}
\min\left\{
d_A^2,\,
\frac{d_Ad_B}{\theta^2}
\right\},
\end{equation}
for a sufficiently small universal constant $c>0$.

For $\theta=p_S/u$ and
$p_S=\Theta(\eps_H)$, we obtain a copy complexity
lower bound of the form
\[
N_H(d_A,d_B,\eps_H)
=
\Omega\left(
\min\left\{
\frac{d_A^2}{u},\,
\frac{d_Ad_Bu}{\eps_H^2}
\right\}
\right).
\]
We observe two competing effects. Increasing the decoy mass dilutes 
the signal and increases the
expected number of retained copies.
Balancing these two terms, we set
\begin{equation}\label{eq:overview-mass-balance}
u
=
\min\left\{
\frac12,\,
L p_S\sqrt{\frac{d_A}{d_B}}
\right\},
\end{equation}
where $L$ is a sufficiently large universal constant.
Substituting this choice into
\eqref{eq:overview-lower-mechanism}
and recalling that $p_S=\Theta(\eps_H)$,
we obtain the desired copy complexity lower bound
\[
N_H(d_A,d_B,\eps_H)
=
\Omega\left(
\min\left\{
\frac{d_A^{3/2}\sqrt{d_B}}{\eps_H},
\frac{d_Ad_B}{\eps_H^2}
\right\}
\right).
\]

The above construction applies for sufficiently
small $\eps_H$.
To cover the remaining parameter range, we establish
an $\Omega(d_Ad_B)$ lower bound at squared Hellinger
gap one using a separate construction.
For trace-distance independence testing,
\citet{yu2021sample} obtained the same dimension scaling 
at a fixed trace-distance gap, up to polylogarithmic factors 
for small $d_B$. Our construction provides 
an $\Omega(d_A d_B)$ lower bound at squared
Hellinger gap one for any $d_A\ge d_B\ge2$.
By monotonicity of the copy complexity in $\eps_H$,
this completes the constant-gap regime.
We defer this construction to
\cref{app:constant-gap}.

\section{Discussion}\label{sec:discussion}

We have established the optimal copy complexity of quantum
independence testing in squared Hellinger distance.
Adapting our strategy to the classical setting removes logarithmic
factors from the upper bound of \citet{seyfried2025testing} and matches
their lower bound in the regime covered by their construction.

The reduction of \citet{flammia2024qmi} extends our
quantum tester to mutual information, but leaves a
logarithmic gap between the upper and lower bounds.
Some logarithmic dependence is unavoidable.
As observed by \citet{bhattacharyya2021nearoptimal},
even for binary random variables, distinguishing
$I(A:B)=0$ from $I(A:B)\geq\eps$ requires
\[
\Omega\left(\frac{\log(1/\eps)}{\eps}\right)
\]
samples.
This follows by considering perfectly correlated
binary variables whose probability of taking
the value one is either zero or of order
$\eps/\log(1/\eps)$.
The same lower bound carries over to the quantum
setting by considering diagonal states.

It remains unclear to what extent the logarithmic
overhead introduced by the reduction to squared
Hellinger distance is necessary, and, in particular,
whether the logarithmic dependence on the promise
gap must multiply the dimension-dependent complexity
of independence testing.
It would be interesting to investigate
whether one can construct hard ensembles that exhibit
both the dimension-dependent hardness of independence
testing and a logarithmic separation between mutual
information and squared Hellinger distance.

On the algorithmic side, one could develop
test statistics tailored directly to mutual information,
such as the empirical mutual information statistic
studied by \citet{bhattacharyya2021nearoptimal} in
the classical setting.

A curious feature of our classical tester is that
it employs a strategy that does not appear to have
a direct quantum counterpart.
In the moderate-error regime, the inverse-moment guarantees
of the add-one estimators allow us to control the variance
of the weighted quadratic statistic through the statistics
of individual empirical counts, even when accurate
marginal estimation is infeasible.
This is responsible in the moderate-error 
regime for the breakdown of a common heuristic that quantum 
complexity may be obtained from classical sample 
complexity by squaring the local dimensions.

Another natural direction of further research 
is the development of a tester for quantum conditional independence.
While its classical counterpart is understood up to
logarithmic factors
\citep{seyfried2025testing,seyfried2026conditional},
only partial results are known in the quantum setting
\citep{gao2025optimal,seyfried2026adaptivity}.

\paragraph*{AI use disclosure.}
The author used GPT-6.2 Sol and Astra to develop the ideas and proofs, to search the 
literature, and to help with the manuscript preparation. The AI mostly helped with the
derivation of the lower bound, and with adaptation of the quantum tester to the 
classical setting, while retaining the approach. The manuscript was iterated on and 
revized manually by the author.  The author has checked the AI-assisted proofs. 
The author takes full responsibility for the content of the manuscript.
\section{Proof of the upper bound}\label{sec:upper}

We prove \cref{thm:upper} following the construction in
\cref{sec:overview-quantum-upper}. We first establish the guarantees
on the learned weights and the collective observable, and then relate
its expectation to the squared Hellinger distance. Recall that
$\sigma=\rho_A\otimes\rho_B$ and $\Delta=\rho-\sigma$.

\subsection{Collective observable}

As described in \cref{sec:overview-quantum-upper}, from each group
of three independent copies of $\rho$ we prepare a pair of registers
$(R_i,S_i)$ in the state $\omega=\rho\otimes\sigma$.
Thus, using $3n$ copies of $\rho$, we obtain the state
$\omega^{\otimes n}$ on which we measure the collective observable.

For a positive definite weighting operator $\tau$, let
\begin{equation}\label{eq:sld}
Y=\Omega_\tau^{-1}(\Delta),
\qquad \Omega_\tau(Y)=\tfrac12(\tau Y+Y\tau)=\Delta.
\end{equation}
In the eigenbasis of $\tau=\sum_i t_i\ket{i}\bra{i}$,
we have $Y_{ij}=2\Delta_{ij}/(t_i+t_j)$. In particular,
$Y$ is Hermitian and the statistic in
\eqref{eq:overview-quantum-witness} satisfies
\begin{equation}\label{eq:weighted-swap}
 T_\tau=\Tr(\Delta Y)=\Tr(\tau Y^2)
 =\sum_{i,j}\frac{2|\Delta_{ij}|^2}{t_i+t_j}.
\end{equation}
For the weighted SWAP observable $X_\tau$ defined in
\eqref{eq:overview-weighted-swap}, we have
\begin{equation}\label{eq:swap-identity}
 \Tr[X_\tau(\Delta\otimes\Delta)]=T_\tau,
 \qquad \Tr_2[X_\tau(I_{AB}\otimes\Delta)]=Y,
\end{equation}
where $\Tr_2$ denotes the partial trace over the second register.
Both identities follow directly from the matrix elements of $X_\tau$.

Recall that the collective observable is given by
\begin{equation}\label{eq:kernel}
 K_{ij}=X_\tau^{R_iR_j}+X_\tau^{S_iS_j}
       -X_\tau^{R_iS_j}-X_\tau^{S_iR_j},
 \qquad Z=\frac{1}{\binom n2}\sum_{i<j}K_{ij}.
\end{equation}
We measure $Z$ as a single Hermitian observable. The individual
$K_{ij}$ need not commute. Since the register pairs are prepared
independently of the copies used to learn $\tau$, we have
\begin{align}\label{eq:exact-centering}
\E[Z\mid\tau]
&=\Tr\bigl[X_\tau(\rho\otimes\rho+\sigma\otimes\sigma
                  -\rho\otimes\sigma-\sigma\otimes\rho)\bigr]
\nonumber\\
&=\Tr[X_\tau(\Delta\otimes\Delta)]=T_\tau.
\end{align}
In particular, under the null hypothesis the expectation vanishes
for every choice of $\tau\succ0$.

\subsection{Learning the weights}

\begin{proof}[Proof of \cref{prop:overview-learned-weights}]
We first consider the regularized estimate of a single state $\xi$
on $\C^d$, obtained from $m$ copies. On the successful estimation
event in \cref{prop:overview-directional}, Young's inequality gives,
for every unit vector $\ket{w}$,
\begin{align*}
 |\bra{w}(\widehat\xi-\xi)\ket{w}|
 &\le C_*\sqrt{\frac dm\left(\bra{w}\xi\ket{w}+\frac dm\right)}\\
 &\le\frac12\bra{w}\xi\ket{w}+K\frac dm,
\end{align*}
where $K=(1+C_*^2)/2$. Since this holds simultaneously for all
unit vectors, the regularized operator
$\tau_\xi=\widehat\xi+K(d/m)I$ satisfies
\begin{equation}\label{eq:marginal-sandwich}
 \frac12\xi\preceq\tau_\xi\preceq\frac32\xi+2K\frac dm I.
\end{equation}
In particular, $\tau_\xi\succeq0$, and
\begin{equation}\label{eq:marginal-defect}
 \xi\succeq c_0\tau_\xi-R_\xi,
 \qquad c_0=\frac23,
 \qquad R_\xi=\frac{4K}{3}\frac dm I.
\end{equation}
We also have
\[
 \Tr R_\xi=\frac{4K}{3}\frac{d^2}{m},
 \qquad \Tr\tau_\xi\le\frac32+2K\frac{d^2}{m}.
\]

Applying the tomography algorithm to each marginal using independent
batches of $m$ copies of $\rho$, we obtain the corresponding
operators $\tau_A,\tau_B,R_A,R_B$. Let $\mathcal G$ denote the event
that both marginal estimates satisfy the directional guarantee.
By a union bound, $\Prob(\mathcal G)\ge0.98$.
On this event, \eqref{eq:marginal-sandwich} implies
\[
 \sigma=\rho_A\otimes\rho_B\preceq4\tau_A\otimes\tau_B.
\]
For the lower bound, applying \eqref{eq:marginal-defect} to the two
marginals in turn yields
\begin{align}
 \sigma
 &\succeq c_0\tau_A\otimes\rho_B-R_A\otimes\rho_B\nonumber\\
 &\succeq c_0^2\tau_A\otimes\tau_B
          -R_A\otimes\rho_B-c_0\tau_A\otimes R_B.
 \label{eq:product-lower}
\end{align}
Here we tensor each marginal inequality only with a positive
semidefinite operator.

For the weighting operator
$\tau=\tau_A\otimes\tau_B+I_{AB}/n$ in
\eqref{eq:overview-product-weight}, define
\begin{equation}\label{eq:joint-weight}
 c=c_0^2=\frac49,
 \qquad R=R_A\otimes\rho_B+c_0\tau_A\otimes R_B+\frac cn I_{AB}.
\end{equation}
Then $R\succeq0$ and
\begin{equation}\label{eq:joint-sandwich}
 c\tau-R\preceq\sigma\preceq4\tau,
 \qquad \tau\succeq\frac1n I_{AB}.
\end{equation}
Moreover,
\begin{align}
 \Tr R
 &=\Tr R_A+c_0\Tr\tau_A\Tr R_B+\frac{cd_A d_B}{n}\nonumber\\
 &=O\left(\frac{d_A^2+d_B^2}{m}
          +\frac{d_A^2d_B^2}{m^2}+\frac{d_A d_B}{n}\right).
 \label{eq:trace-defect-full}
\end{align}
This proves the proposition. In particular, if $m\ge d_B^2$,
using $d_A\ge d_B$ we obtain
\begin{equation}\label{eq:trace-defect}
 \Tr R=O\left(\frac{d_A^2}{m}+\frac{d_A d_B}{n}\right).
\end{equation}
\end{proof}

\subsection{Variance of the collective observable}

\begin{proof}[Proof of \cref{prop:overview-variance}]
Fix a weighting operator $\tau$ satisfying $\sigma\preceq C\tau$
and $\tau\succeq I_{AB}/n$. All expectations and variances below
are conditional on this choice of $\tau$, with $n\ge2$.
The expectation of $Z$ was established in
\eqref{eq:exact-centering}.

We adapt the weighted-SWAP variance calculation of
\citet[Section 6.2]{badescu2017certification} to the paired kernel
$K_{ij}$. The pair-overlap count is the order-two case of the
quantum U-statistic variance decomposition
\citep[Lemma 6.4]{guta2010quantum}.
For Hermitian observables $K,L$, denote their symmetrized covariance by
\[
 \Cov_{\rm sym}(K,L)=\tfrac12\E[KL+LK]-\E[K]\E[L].
\]
In the expansion of $Z^2$, the covariance of two terms is zero
when they act on disjoint sets of register pairs. The remaining
contributions come from $\binom n2$ identical pairs of terms and
$6\binom n3$ ordered pairs of distinct terms that share one register
pair. Using the permutation symmetry of $\omega^{\otimes n}$, we may express
\begin{equation}\label{eq:cov-counting}
 \Var Z=\frac{2}{n(n-1)}\Var K_{12}
       +\frac{4(n-2)}{n(n-1)}\Cov_{\rm sym}(K_{12},K_{13}).
\end{equation}
For $n=2$, the second contribution is absent.

\paragraph{Identical pairs.}
Denote $h_i=\rho_{ii}+\sigma_{ii}$ in the eigenbasis of $\tau$.
Using the operator inequality $(\sum_{k=1}^4 A_k)^2\preceq
4\sum_{k=1}^4 A_k^2$ for Hermitian operators $A_k$, and the identity
\[
 X_\tau^2=\sum_{i,j}\frac{4}{(t_i+t_j)^2}\ket{ij}\bra{ij},
\]
we obtain
\begin{equation}\label{eq:pair-var}
 \Var K_{12}\le\E[K_{12}^2]
 \le16\sum_{i,j}\frac{h_i h_j}{(t_i+t_j)^2}
 \le4\left(\sum_i\frac{h_i}{t_i}\right)^2,
\end{equation}
where the last inequality follows from $(t_i+t_j)^2\ge4t_it_j$.
Since $h_i=2\sigma_{ii}+\Delta_{ii}$, $\sigma\preceq C\tau$,
and $t_i\ge1/n$, the Cauchy--Schwarz inequality gives
\begin{align*}
 \sum_i\frac{h_i}{t_i}
 &\le2Cd_A d_B+\sum_i\frac{|\Delta_{ii}|}{t_i}\\
 &\le2Cd_A d_B+
 \left(\sum_i\frac{|\Delta_{ii}|^2}{t_i}\right)^{1/2}
 \left(\sum_i\frac1{t_i}\right)^{1/2}\\
 &\le2Cd_A d_B+\sqrt{nd_A d_B T_\tau}.
\end{align*}
Here we used the diagonal contribution to $T_\tau$ in
\eqref{eq:weighted-swap}. Substituting into \eqref{eq:pair-var} yields
\begin{equation}\label{eq:equal-pair-final}
 \Var K_{12}=O(d_A^2d_B^2+nd_A d_B T_\tau).
\end{equation}

\paragraph{Overlapping pairs.}
Taking the partial expectation of $K_{12}$ over the second register
pair in the state $\omega$ and using \eqref{eq:swap-identity}, we obtain
\[
 L_1=Y^{R_1}-Y^{S_1}.
\]
Since register pairs 2 and 3 are independent, taking the partial
expectations of $K_{12}K_{13}$ and $K_{13}K_{12}$ over these pairs
gives $L_1^2$ in either case. Consequently,
\begin{align}
 \Cov_{\rm sym}(K_{12},K_{13})
 &=\Var_\omega L_1=\Var_\rho Y+\Var_\sigma Y\nonumber\\
 &\le\Tr[(\rho+\sigma)Y^2]\nonumber\\
 &\le2CT_\tau+\Tr(\Delta Y^2).
 \label{eq:overlap-var}
\end{align}
By \eqref{eq:sld} and cyclicity of the trace,
\[
 \Tr(\Delta Y^2)=\Tr(\tau Y^3)
 \le\norm{Y}_\infty\Tr(\tau Y^2)=\norm{Y}_\infty T_\tau.
\]
Moreover, since $\tau\succeq I_{AB}/n$,
\[
 T_\tau=\Tr(\tau Y^2)\ge\frac1n\norm{Y}_2^2
 \ge\frac1n\norm{Y}_\infty^2.
\]
Combining these inequalities with \eqref{eq:overlap-var}, we get
\begin{equation}\label{eq:overlap-var-final}
 \Cov_{\rm sym}(K_{12},K_{13})
 =O(T_\tau+\sqrt n\,T_\tau^{3/2}).
\end{equation}

Finally, substituting \eqref{eq:equal-pair-final} and
\eqref{eq:overlap-var-final} into \eqref{eq:cov-counting} gives
\begin{align}
 \Var(Z\mid\tau)
 &=O\left(\frac{d_A^2d_B^2+nd_A d_B T_\tau}{n^2}
          +\frac{T_\tau+\sqrt n\,T_\tau^{3/2}}{n}\right)\nonumber\\
 &=O\left(\frac{d_A^2d_B^2}{n^2}+\frac{d_A d_B}{n}T_\tau
          +\frac{T_\tau^{3/2}}{\sqrt n}\right),
 \label{eq:variance-final}
\end{align}
as claimed.
\end{proof}

\subsection{Relating the weighted statistic to the Hellinger distance}

\begin{proof}[Proof of \cref{prop:overview-robust-comparison}]
Fix a finite-outcome POVM $\{M_x\}_x$ and denote
\[
 p_x=\Tr(M_x\rho),\qquad q_x=\Tr(M_x\sigma),\qquad
 t_x=\Tr(M_x\tau),\qquad r_x=\Tr(M_xR).
\]
We discard any zero effects, so that $t_x>0$.
The assumption $\sigma\succeq c\tau-R$ implies
$q_x\ge ct_x-r_x$ for every $x$.

The classical quadratic bound for the measured distributions uses
the symmetric logarithmic derivative argument of
\citet{braunstein1994statistical}. By \eqref{eq:sld},
\[
 p_x-q_x=\operatorname{Re}\Tr(\tau M_xY).
\]
Applying Hilbert--Schmidt Cauchy--Schwarz inequality to
$M_x^{1/2}\tau^{1/2}$ and $M_x^{1/2}Y\tau^{1/2}$ gives
\[
 (p_x-q_x)^2\le t_x\Tr(\tau YM_xY).
\]
Summing over the measurement outcomes, we obtain
\begin{equation}\label{eq:measurement-contraction}
 \sum_x\frac{(p_x-q_x)^2}{t_x}
 \le\Tr(\tau Y^2)=T_\tau.
\end{equation}

We now split the measurement outcomes into
$\mathcal H=\{x:q_x\ge ct_x/2\}$ and its complement $\mathcal L$.
For $x\in\mathcal H$, the weight $t_x$ is bounded in terms of $q_x$,
and hence
\begin{align*}
 \sum_{x\in\mathcal H}(\sqrt{p_x}-\sqrt{q_x})^2
 &\le\sum_{x\in\mathcal H}\frac{(p_x-q_x)^2}{q_x}\\
 &\le\frac2c\sum_{x\in\mathcal H}\frac{(p_x-q_x)^2}{t_x}
 \le\frac2c T_\tau.
\end{align*}
For $x\in\mathcal L$, we have $r_x>ct_x/2$. Therefore
\[
 \sum_{x\in\mathcal L}t_x
 \le\frac2c\sum_x r_x=\frac2c\Tr R.
\]
Using $(\sqrt{p_x}-\sqrt{q_x})^2\le|p_x-q_x|$ and the
Cauchy--Schwarz inequality, we obtain
\begin{align*}
 \sum_{x\in\mathcal L}(\sqrt{p_x}-\sqrt{q_x})^2
 &\le\sum_{x\in\mathcal L}|p_x-q_x|\\
 &\le\left(\sum_{x\in\mathcal L}t_x\right)^{1/2}
       \left(\sum_{x\in\mathcal L}\frac{(p_x-q_x)^2}{t_x}\right)^{1/2}\\
 &\le\sqrt{\frac{2\Tr R}{c}T_\tau},
\end{align*}
where the last inequality also uses \eqref{eq:measurement-contraction}.

Finally, by the variational characterization of fidelity
\citep{fuchs1995statistical},
\[
\DB(\rho,\sigma)
=\sup_{\{M_x\}_x}\sum_x(\sqrt{p_x}-\sqrt{q_x})^2.
\]
Combining the bounds for $\mathcal H$ and $\mathcal L$ and taking the
supremum over POVMs proves
\begin{equation}\label{eq:robust}
 \DB(\rho,\sigma)\le\frac2c T_\tau
 +\sqrt{\frac{2\Tr R}{c}T_\tau}.
\end{equation}
Neither $\rho$ nor $\sigma$ is required to be full-rank.
\end{proof}

\subsection{Decision rule and copy complexity}

We now complete the proof of the weighted upper bound in
\cref{thm:upper}. We use $m$ copies of $\rho$ for each of the two
marginal estimates, and $3n$ fresh copies of $\rho$ to prepare the
register pairs. If either regularized marginal estimate is not
positive semidefinite, we accept the null hypothesis without
measuring $Z$. Otherwise, we construct $\tau$ as in
\eqref{eq:overview-product-weight} and measure $Z$. The test rejects
if the outcome exceeds $Ld_A d_B/(2n)$, where $L$ is a sufficiently large
universal constant.

\paragraph{Detection threshold.}
On the successful estimation event $\mathcal G$, the assumptions of
\cref{prop:overview-variance} hold. Under the null hypothesis,
$T_\tau=0$, so Chebyshev's inequality gives
\[
 \Prob\left[Z>\frac{Ld_A d_B}{2n}\,\middle|\,\tau,H_0\right]
 \le\frac{4n^2\Var(Z\mid\tau)}{L^2d_A^2d_B^2}=O(L^{-2}).
\]
On the other hand, whenever $T_\tau\ge Ld_A d_B/n$, we have
\begin{align*}
 \Prob\left[Z\le\frac{Ld_A d_B}{2n}\,\middle|\,\tau\right]
 &\le\frac{4\Var(Z\mid\tau)}{T_\tau^2}\\
 &=O\left(\frac1{L^2}+\frac1L+\frac1{\sqrt{Ld_A d_B}}\right).
\end{align*}
Choosing $L$ sufficiently large, both conditional error probabilities
are at most $1/6$ in their respective regimes.

\paragraph{Hellinger separation.}
On $\mathcal G$, applying
\cref{prop:overview-robust-comparison} and
\eqref{eq:dist-comparison} with the guarantees
\eqref{eq:joint-sandwich} and \eqref{eq:trace-defect}
gives \eqref{eq:overview-signal-comparison}.
As shown in the technical overview, the budget conditions
\eqref{eq:overview-budget-conditions}, with sufficiently
large universal constants $C_1,C_2$, ensure that
$\HH(\rho,\sigma)\ge\eps_H$ implies
$T_\tau\ge Ld_A d_B/n$.

\paragraph{Copy complexity.}
Taking $m$ and $n$ as in \eqref{eq:overview-budget-choice}
with a sufficiently large universal constant $C$
ensures that these conditions hold.
On every training outcome in $\mathcal G$, the conditional
error probability is at most $1/6$ under either hypothesis.
Since $\Prob(\mathcal G)\ge0.98$, the total error probability
does not exceed $1/3$.
The algorithm uses
\[
 2m+3n
 =O\left(d_A^2+
 \frac{d_A^{3/2}\sqrt{d_B}}{\eps_H}\right)
\]
copies, establishing the weighted upper bound.

\subsection{The unweighted tester}

The upper bound for the unweighted tester can be derived
following the same approach as for the weighted one,
by setting $\tau=I_{AB}$, in which case
$X_\tau=\mathrm{SWAP}$ and $T_I=\norm{\Delta}_2^2$.
Essentially the same calculation was carried out by
\citet{yu2021sample}, who established an independence
tester in trace distance with copy complexity
$O(d_A d_B/\delta^2)$.

By \eqref{eq:dist-comparison} and \eqref{eq:bures-trace},
\[
 \HH(\rho,\sigma)\le2\norm{\rho-\sigma}_1.
\]
Thus, applying the identity tester of \citet{yu2021sample}
to $\rho$ and $\sigma=\rho_A\otimes\rho_B$ with
$\delta=\eps_H/4$ yields a tester with copy complexity
$O(d_A d_B/\eps_H^2)$.

Selecting the better of the two testers, using only
the known parameters $d_A,d_B,\eps_H$, establishes
\eqref{eq:h-upper}.

\section{A classical independence testing algorithm}\label{sec:classical}

We prove \cref{thm:classical-summary} following the construction in
\cref{sec:overview-classical}. As in the quantum setting, we use
independent estimates of the marginals to determine the weights of a
quadratic statistic and center it at the true product of the
marginals. The moment guarantees of the classical add-one estimator
allow us to use the weighted statistic in both parameter regimes.

Let $P$ be an unknown distribution on $[d_A]\times[d_B]$, with
$d_A\ge d_B\ge2$. Recall that
\[
p_i=\sum_j P_{ij},\qquad q_j=\sum_i P_{ij},\qquad
Q_{ij}=p_iq_j,\qquad \Delta_{ij}=P_{ij}-Q_{ij}.
\]
We use the normalized squared Hellinger distance
$h^2(P,Q)=\frac12\sum_{i,j}(\sqrt{P_{ij}}-\sqrt{Q_{ij}})^2$.
Throughout this section, we use $z=(i,j)$ to index a cell of the joint
alphabet and regard $P,Q,\Delta$ as vectors when convenient.

\subsection{The weighted quadratic statistic and its estimator}

For a positive reference $\tau$, the quantum weighted quadratic
statistic reduces to the classical statistic
\[
 W=\sum_z\frac{\Delta_z^2}{\tau_z}
\]
introduced in \eqref{eq:overview-classical-witness}.
As described in the technical overview, we use $3n$ independent samples
from $P$ to construct $n$ pairs $(U_r,V_r)\sim P\otimes Q$,
independently of the samples used to learn $\tau$.
Let $e_z$ be the standard coordinate vector associated with cell $z$, and set
\[
Z_r=e_{U_r}-e_{V_r},\qquad \Lambda=\operatorname{diag}(1/\tau_z).
\]
The kernel and the U-statistic \eqref{eq:overview-classical-statistic}
can then be expressed as
\begin{equation}\label{eq:cl-statistic}
K_{rs}=Z_r^\top\Lambda Z_s,\qquad
\widehat W=\frac{1}{\binom n2}\sum_{r<s}K_{rs}.
\end{equation}
This is the classical version of the collective weighted-SWAP
observable \eqref{eq:kernel}. It is also the paired kernel estimator of squared maximum
mean discrepancy for the weighted collision kernel
$k(z,z')=\mathbf{1}\{z=z'\}/\tau_z$
\citep[Lemma~6, Eq.~(4)]{gretton2012kernel}.

Since the pairs are independent of one another and of $\tau$, and
$\E[Z_r\mid\tau]=\Delta$, we have
\begin{equation}\label{eq:cl-mean}
\E[\widehat W\mid\tau]=\Delta^\top\Lambda\Delta=W.
\end{equation}
In particular, under the null hypothesis this expectation vanishes
for any choice of the weights.

For implementation, one may instead use the Rao--Blackwellized
estimator obtained by averaging over pairings of the two sample lists
(the all-cross-pairs kernel estimator of \citealp[Lemma~6, Eq.~(3)]{gretton2012kernel}).
It can be computed directly from the two histograms and has the same
expectation and no larger variance. We choose to use the paired formulation
for the analysis to preserve the analogy with the quantum tester.

\subsection{Learning the weights}

Recall the construction in \eqref{eq:overview-classical-product-weight}.
Using two independent batches of $m\ge d_B$ samples each, we obtain the
marginal counts $N_i$ and $M_j$, respectively, and construct the reference
\begin{equation}\label{eq:cl-reference}
 \tau_{ij}=u_iv_j+s,\qquad
 u_i=\frac{N_i+1}{m},\qquad v_j=\frac{M_j+1}{m},\qquad
 s=\frac{1}{md_B}.
\end{equation}
The add-one estimates are unnormalized versions of the ones studied
in \citet[Proposition~2.16 and Lemma~4.5]{flammia2024qmi}.
The floor bounds the largest inverse weight, and its total contribution
to the reference mass is $d_Ad_Bs=d_A/m$.

We establish the two guarantees of \cref{prop:overview-classical-weights}
separately. We first prove the inverse-moment bound that will be used
in the variance analysis, and relate the statistic to the
Hellinger distance afterwards.

\begin{proof}[Proof of \eqref{eq:weights-guarantee-overview}]
For $N\sim\operatorname{Bin}(m,p)$ and $u=(N+1)/m$, we have
\begin{equation}\label{eq:cl-add-one-moments}
 \E\left[\frac{p^2}{u^2}\right]
 \le\min\{2,m^2p^2\}.
\end{equation}
The case $p=0$ is immediate. For $p>0$, we use
the binomial coefficient identity
\[
\frac{1}{(k+1)(k+2)}\binom{m}{k}
=
\frac{1}{(m+1)(m+2)}\binom{m+2}{k+2}.
\]
It follows that
\begin{align*}
 \E\left[\frac{1}{(N+1)(N+2)}\right]
 &=
 \sum_{k=0}^m
 \binom{m}{k}
 \frac{p^k(1-p)^{m-k}}
 {(k+1)(k+2)}\\
 &=
 \frac{1}{(m+1)(m+2)p^2}
 \sum_{k=0}^m
 \binom{m+2}{k+2}p^{k+2}(1-p)^{m-k}\\
 &=
 \frac{\Pr\{\operatorname{Bin}(m+2,p)\ge2\}}
 {(m+1)(m+2)p^2}.
\end{align*}
This is the second-order counterpart of the inverse-count
calculation in \citet[Proposition~2.16]{flammia2024qmi}.

Using $(N+1)^{-2}\le 2/((N+1)(N+2))$, we obtain
\[
 \E\left[\frac{p^2}{u^2}\right]
 =
 m^2p^2\E\left[\frac{1}{(N+1)^2}\right]
 \le
 \frac{2m^2}{(m+1)(m+2)}
 \le 2.
\]
On the other hand, since $N+1\ge1$, then
\[
\E\left[\frac{p^2}{u^2}\right]\le m^2p^2.
\]
Combining the two bounds gives \eqref{eq:cl-add-one-moments}.

For the add-one estimates of a distribution $(p_i)$ on $d$ symbols,
summing \eqref{eq:cl-add-one-moments}, we obtain
\begin{equation}\label{eq:cl-aggregate-moments}
\E\sum_i\frac{p_i^2}{u_i^2}\le2\min\{d,m\},
\end{equation}
where the bound by $2m$ follows from $\min\{2,x^2\}\le2x$ for $x\ge0$
and $\sum_i p_i=1$. The counts within a marginal histogram need not
be independent.

Let
\begin{equation}\label{eq:cl-inverse-square}
L=\sum_{i,j}\frac{Q_{ij}^2}{\tau_{ij}^2},\qquad
L_m=d_B\min\{d_A,m\}.
\end{equation}
Since $\tau_{ij}\ge u_iv_j$ and the marginal estimation batches are
independent, applying \eqref{eq:cl-aggregate-moments} to each marginal yields
\begin{align*}
 \E L
 &\le\left(\E\sum_i\frac{p_i^2}{u_i^2}\right)
       \left(\E\sum_j\frac{q_j^2}{v_j^2}\right)\\
 &\le4\min\{d_A,m\}\min\{d_B,m\}=4L_m.
\end{align*}
By Markov's inequality, we obtain
\begin{equation}\label{eq:cl-good-variance-training}
 L\le400L_m
\end{equation}
with probability at least $0.99$.
\end{proof}

Unlike a bound based on simultaneous relative accuracy of the marginal
estimates, \eqref{eq:cl-good-variance-training} improves as we reduce
the marginal sample budget below $d_A$. This is the property of the
learned weights that we exploit in the moderate-error regime.

\subsection{Variance of the estimator}

\begin{proof}[Proof of \cref{prop:overview-classical-variance}]
We condition on the learned weights $\tau$ throughout.
The expectation of $\widehat W$ was established in
\eqref{eq:cl-mean}.
As in the quantum analysis, the variance is determined by the
contributions of identical and overlapping pairs of indices in
the expansion of the second moment.
In the classical setting, it is convenient to account for
these contributions through the order-two Hoeffding
decomposition \citep[Section~5]{hoeffding1948class}.

Write $Z_r=\Delta+\xi_r$, where the $\xi_r$ are independent
centered vectors. Expanding \eqref{eq:cl-statistic}, we obtain
\[
\widehat W-W
=
\frac2n\sum_r\Delta^\top\Lambda\xi_r
+
\frac1{\binom n2}\sum_{r<s}\xi_r^\top\Lambda\xi_s.
\]
The two sums constitute the linear and the quadratic terms of
the Hoeffding decomposition, respectively.
They are uncorrelated, and distinct unordered pairs in the
quadratic sum have zero covariance, even if they share one
index. Indeed, in each of the corresponding cross terms,
an independent centered vector appears only once, e.g.,
\[
\E\left[
(\xi_1^\top\Lambda\xi_2)(\xi_1^\top\Lambda\xi_3)
\mid\xi_1,\xi_2
\right]
=
(\xi_1^\top\Lambda\xi_2)
\xi_1^\top\Lambda\E[\xi_3]
=0.
\]
The variance decomposition for second-order U-statistics
therefore gives
\[
\Var(\widehat W\mid\tau)
=
\frac4n\E[(\Delta^\top\Lambda\xi_1)^2\mid\tau]
+
\frac1{\binom n2}
\E[(\xi_1^\top\Lambda\xi_2)^2\mid\tau].
\]

Since $Z_r=e_{U_r}-e_{V_r}$, with $U_r$ and $V_r$
independently distributed according to $P$ and $Q$,
respectively, its covariance matrix is
\[
\Sigma
=
\operatorname{diag}(P+Q)-PP^\top-QQ^\top.
\]
Using $\E[\xi_r\xi_r^\top\mid\tau]=\Sigma$, we obtain
\[
\E[(\Delta^\top\Lambda\xi_1)^2\mid\tau]
=
\Delta^\top\Lambda\Sigma\Lambda\Delta.
\]
Similarly, by independence of $\xi_1$ and $\xi_2$,
\begin{align*}
\E[(\xi_1^\top\Lambda\xi_2)^2\mid\tau]
&=
\E[\xi_1^\top\Lambda\Sigma\Lambda\xi_1\mid\tau]\\
&=
\Tr(\Lambda\Sigma\Lambda\Sigma).
\end{align*}
Thus,
\begin{equation}\label{eq:cl-covariance-variance}
\Var(\widehat W\mid\tau)
=
\frac4n\Delta^\top\Lambda\Sigma\Lambda\Delta
+
\frac{2}{n(n-1)}\Tr(\Lambda\Sigma\Lambda\Sigma).
\end{equation}

Since $0\preceq\Sigma\preceq\operatorname{diag}(P+Q)$,
the first term can be bounded using
\[
\Delta^\top\Lambda\Sigma\Lambda\Delta
\le
\sum_z\frac{(P_z+Q_z)\Delta_z^2}{\tau_z^2}.
\]
For the second term, we use
\[
0\preceq\Lambda^{1/2}\Sigma\Lambda^{1/2}
\preceq\operatorname{diag}((P_z+Q_z)/\tau_z).
\]
By cyclicity of the trace and using $\Tr X^2 \le \Tr Y^2$ for 
$0 \preceq X \preceq Y$, we obtain
\[
\Tr(\Lambda\Sigma\Lambda\Sigma)
=
\Tr[(\Lambda^{1/2}\Sigma\Lambda^{1/2})^2]
\le
\sum_z\frac{(P_z+Q_z)^2}{\tau_z^2}.
\]
Substituting these bounds into
\eqref{eq:cl-covariance-variance} yields
\begin{equation}\label{eq:cl-exact-variance}
\Var(\widehat W\mid\tau)
\le
\frac4n\sum_z\frac{(P_z+Q_z)\Delta_z^2}{\tau_z^2}
+
\frac{2}{n(n-1)}
\sum_z\frac{(P_z+Q_z)^2}{\tau_z^2},
\end{equation}
proving the variance bound in
\cref{prop:overview-classical-variance}.
\end{proof}

\paragraph{Variance with the spectral floor.}
We now use the inverse-moment bound and the regularization of the
reference to control the two terms in \eqref{eq:cl-exact-variance}.
Expressing $P+Q=2Q+\Delta$ and using $\tau_z\ge s$, we obtain
\begin{align*}
\sum_z\frac{(P_z+Q_z)^2}{\tau_z^2}
&\le 8L+2\sum_z\frac{\Delta_z^2}{\tau_z^2}
\le 8L+\frac{2W}{s},\\
\sum_z\frac{(P_z+Q_z)\Delta_z^2}{\tau_z^2}
&\le\left(2\max_z\frac{Q_z}{\tau_z}
            +\max_z\frac{|\Delta_z|}{\tau_z}\right)W\\
&\le 2\sqrt L\,W+\frac{W^{3/2}}{\sqrt s}.
\end{align*}
In the last inequality, we used $Q_z/\tau_z\le\sqrt L$ and
$\Delta_z^2/\tau_z^2\le W/s$ for each $z$.
Substituting these estimates into \eqref{eq:cl-exact-variance} gives
\begin{equation}\label{eq:cl-regularized-variance}
\Var(\widehat W\mid\tau)=O\left(
\frac{L}{n^2}+\frac{W}{n^2s}
+\frac{\sqrt L\,W}{n}+\frac{W^{3/2}}{n\sqrt s}\right).
\end{equation}
As in the quantum variance bound \eqref{eq:overview-quantum-variance},
only the first term remains under the null hypothesis. In the classical
case, the bound on $L$ improves with a smaller marginal estimation
budget, reducing this term for a fixed number of testing samples.

On the event \eqref{eq:cl-good-variance-training}, taking
$n=m$ and $s=1/(md_B)$ we get
\begin{equation}\label{eq:cl-balanced-variance}
\Var(\widehat W\mid\tau)=O\left(
\frac{L_m}{m^2}+\frac{\sqrt{L_m}\,W}{m}
+\sqrt{\frac{d_B}{m}}W^{3/2}\right),
\end{equation}
where we have used $m\ge d_B$, and hence $\sqrt{L_m}\ge d_B$, to absorb
the term $W/(m^2s)$ into the term linear in $W$.

\subsection{Relating the weighted statistic to the Hellinger distance}

As discussed in the technical overview, the upward bias of the
reference can be controlled in aggregate. We use this fact to
quantify the loss in separation from using learned weights instead
of the ideal reference $Q$.

\begin{proof}[Proof of \eqref{eq:statistic-guarantee-overview}]
For each cell, set
\[
 a_z=\frac{\sqrt{P_z}-\sqrt{Q_z}}{\sqrt{P_z}+\sqrt{Q_z}},
\]
with $a_z=0$ when $P_z=Q_z=0$. Since
$\Delta_z a_z=(\sqrt{P_z}-\sqrt{Q_z})^2$, the Cauchy--Schwarz inequality gives
\begin{equation}\label{eq:cl-hellinger-cs}
 4h^4(P,Q)=\left(\sum_z\Delta_z a_z\right)^2
 \le W\sum_z\tau_z a_z^2.
\end{equation}
By independence of the marginal estimation batches, the first moment
of the reference is
\[
 \E[\tau_{ij}]=Q_{ij}+\frac{p_i+q_j}{m}+\frac{1}{m^2}+s.
\]
The excess over $Q_{ij}$ is nonnegative in every cell, and its total
mass satisfies
\[
 \sum_z(\E[\tau_z]-Q_z)
 =\frac{d_A+d_B}{m}+\frac{d_Ad_B}{m^2}+d_Ad_Bs
 \le\frac{4d_A}{m},
\]
where $m\ge d_B$ and $d_A\ge d_B$.
Since $a_z^2\le1$ and
$Q_z a_z^2\le(\sqrt{P_z}-\sqrt{Q_z})^2$, we obtain
\begin{align*}
\E\sum_z\tau_z a_z^2
&=
\sum_z Q_z a_z^2
+
\sum_z(\E[\tau_z]-Q_z)a_z^2\\
&\le
2h^2(P,Q)+\frac{4d_A}{m}.
\end{align*}
By Markov's inequality, with probability at least $0.99$
over the marginal estimation samples, we have
\[
\sum_z\tau_z a_z^2
\le100\left(2h^2(P,Q)+\frac{4d_A}{m}\right).
\]
On this event, the Cauchy--Schwarz inequality
\eqref{eq:cl-hellinger-cs} gives
\[
W
\ge\frac{4h^4(P,Q)}{\sum_z\tau_z a_z^2}
\ge\frac{h^4(P,Q)}{100(h^2(P,Q)+d_A/m)}.
\]
Since the function $x\mapsto x^2/(x+d_A/m)$ is
increasing for $x\ge0$, the alternative hypothesis
$h^2(P,Q)\ge\eps_H$ implies
\begin{equation}\label{eq:cl-hellinger-bound}
 W\ge\frac{\eps_H^2}{100(\eps_H+d_A/m)}.
\end{equation}
This proves the separation guarantee
\eqref{eq:statistic-guarantee-overview}.
\end{proof}

\subsection{Decision rule and sample complexity}

\paragraph{Detection threshold.}
We take $n=m$ as in the quantum weighted tester and reject independence
if
\begin{equation}\label{eq:cl-decision-rule}
 \widehat W>\frac{K\sqrt{L_m}}{2m},
\end{equation}
where $K$ is a sufficiently large universal constant.
On the event \eqref{eq:cl-good-variance-training}, the variance bound
\eqref{eq:cl-balanced-variance} applies.
Under the null hypothesis, $W=0$, so Chebyshev's inequality gives a
conditional rejection probability of $O(K^{-2})$.
Under the alternative hypothesis, whenever $W\ge K\sqrt{L_m}/m$,
\eqref{eq:cl-balanced-variance} implies
\[
 \frac{\Var(\widehat W\mid\tau)}{W^2}
 =O\left(\frac1{K^2}+\frac1K+
               \sqrt{\frac{d_B}{K\sqrt{L_m}}}\right)
 =O\left(\frac1{K^2}+\frac1K+\frac1{\sqrt K}\right).
\]
Since the rejection threshold is at most $W/2$, Chebyshev's inequality
gives a small conditional error probability for sufficiently
large $K$.

\paragraph{Choice of the sample budget.}
By the separation bound \eqref{eq:cl-hellinger-bound}, it suffices to
choose $m$ such that
\begin{equation}\label{eq:cl-budget}
 \frac{m\eps_H^2}{\eps_H+d_A/m}\ge100K\sqrt{L_m}.
\end{equation}
Equivalently, up to sufficiently large universal constant factors,
we require
\begin{equation}\label{eq:cl-budget-conditions}
 m\eps_H\gtrsim\sqrt{L_m},\qquad
 m^2\eps_H^2\gtrsim d_A\sqrt{L_m}.
\end{equation}
Recall that $L_m=d_B\min\{d_A,m\}$. Since $d_A\ge\sqrt{L_m}$,
the second constraint implies the first (with appropriate constants).
Thus, the two regimes are determined by whether $L_m$ saturates at
$d_Ad_B$ or scales as $md_B$.

Let
\[
 m_0=\min\left\{
 \frac{d_A^{3/4}d_B^{1/4}}{\eps_H},
 \frac{d_A^{2/3}d_B^{1/3}}{\eps_H^{4/3}}
 \right\}.
\]
In the high-precision regime $\eps_H\le(d_B/d_A)^{1/4}$, the first
expression attains the minimum and $m_0\ge d_A$. In the moderate-error regime
$\eps_H\ge(d_B/d_A)^{1/4}$, the second attains the minimum and
$d_B\le m_0\le d_A$.
In both regimes, direct substitution yields
\[
m_0^2\eps_H^2=d_A\sqrt{d_B\min\{d_A,m_0\}}.
\]
Consequently, the choice $m=n=\lceil C m_0\rceil$ satisfies
\eqref{eq:cl-budget-conditions}, and hence \eqref{eq:cl-budget},
for a sufficiently large universal constant $C$,
since $\sqrt{L_m}$ grows at most as $\sqrt m$,
whereas the left-hand side of the second constraint
grows quadratically in $m$.

\paragraph{Sample complexity.}
The variance and separation guarantees hold simultaneously with
probability at least $0.98$ under the alternative hypothesis, and the
variance guarantee holds with probability at least $0.99$ under the
null hypothesis. By choosing $K$ sufficiently large, the conditional
error on the corresponding successful estimation events is at most
$1/6$, so the total error probability is less than $1/3$ under either
hypothesis. The algorithm uses $2m$ samples to learn the weights and
$3n$ samples to estimate the statistic, resulting in a total sample complexity
\[
2m+3n=O\left(\min\left\{
\frac{d_A^{3/4}d_B^{1/4}}{\eps_H},
\frac{d_A^{2/3}d_B^{1/3}}{\eps_H^{4/3}}
\right\}\right),
\]
which proves \cref{thm:classical-summary}.

The corresponding upper bound for classical mutual information testing
follows by the same reduction as in \cref{prop:mi-reduction}, using
\citet[Corollary~4.2]{flammia2024qmi} and adjusting for the normalization
of $h^2$.

\section{Proof of the lower bound}\label{sec:lower}

To prove \cref{thm:lower}, we construct two ensembles of states:
product states and states at squared Hellinger distance at least
$\eps_H$ from the product of their marginals. We first consider
sufficiently small $\eps_H\le\eps_{H,0}$ and sufficiently large
$d_A\ge d_0$. The classical construction of
\citet[Section 6.1]{seyfried2025testing} uses heavy rows to conceal
perturbations in light rows, following
\citet[Proposition 3.8]{diakonikolas2016approach}. We adapt this
construction by decomposing $A$ into a reference sector, a signal
sector, and a decoy sector.
The null and alternative states have identical marginals and differ
only on the signal sector. The mass of the signal sector determines
the Hellinger separation, while the decoy sector conceals the signal
support under a common random orientation.

We reveal the orientation of the reference sector to the tester.
This can only make the testing task easier, so a lower bound for
this experiment applies to the original task.
Writing
\[
u=p_S+p_D,\qquad \theta=\frac{p_S}{u},
\]
for the combined mass of the signal and decoy sectors and the fraction
of signal mass within them, respectively, the expected number of
copies outside the reference sector is $nu$. We show that the
retained ensembles are indistinguishable with small constant advantage
whenever the number $J$ of retained copies satisfies
\begin{equation}\label{eq:retained-regimes}
J\le c\min\left\{d_A^2,\frac{d_A d_B}{\theta^2}\right\},
\end{equation}
for a sufficiently small universal constant $c>0$.
The first cutoff arises from the restriction to typical Schur--Weyl sectors.
The second comes from controlling all orders of a perturbation
expansion on these sectors. Optimization of the decoy mass 
yields lower bounds in both regimes. The extensions to 
the cases $d_A \le d_0$ and $\eps_{H,0}<\eps_H\le1$ are provided in
\cref{app:bounded-dimensions,app:constant-gap}, respectively.

\subsection{Ensemble testing}

For probability measures $\mu_0$ and $\mu_1$ on null and alternative states,
respectively, we denote
\begin{equation}\label{eq:mixtures}
 M_x^{(n)}=\E_{\rho\sim\mu_x}\rho^{\otimes n},\qquad x=0,1.
\end{equation}
The state is drawn once from the corresponding ensemble, and all
the supplied $n$ copies are of the same drawn state.
By the Holevo--Helstrom theorem \citep{helstrom1967detection,holevo1973statistical},
the optimal average success probability of distinguishing two equally
likely ensemble hypotheses is
\begin{equation}\label{eq:helstrom}
p_{\mathrm{opt}} = \frac12\left(1+\td(M_0^{(n)},M_1^{(n)})\right).
\end{equation}
Consequently, it suffices to construct ensembles supported on the two
promise classes whose averaged states have trace distance less than
$1/3$: a tester that succeeds with probability at least $2/3$ on every
promised state must also succeed with at least the same probability 
on the ensembles.

\subsection{The three-sector construction}

\paragraph{The signal perturbation.}

For $d_A \ge 12$, choose an orthogonal decomposition
\begin{equation}\label{eq:sector-ranks}
 A=\mathsf R\oplus\mathsf S\oplus\mathsf D,\qquad
 d_S=d_D=2\lfloor d_A/6\rfloor,\quad d_R=d_A-d_S-d_D,
\end{equation}
where $d_R$, $d_S$, and $d_D$ are sector dimensions, all of order $d_A$.
The signal block $\mathsf S\otimes B$ has even dimension $N=d_S d_B$.
As in the mixedness-testing construction of
\citet[Section 4.2]{odonnell2015spectrum}, we start with a traceless
Hermitian involution $G$ on this block.
\begin{equation}
 G^2=I_N,\qquad G=G^\dagger,\qquad \Tr G=0.
\end{equation}
For Haar-random $V\in U(N)$, let $X_V=VGV^\dagger$ and define
\begin{equation}\label{eq:local-projection}
 H_V=X_V-\Tr_B(X_V)\otimes I_B/d_B
                  -(I_S/d_S)\otimes\Tr_S(X_V).
\end{equation}
The map $X_V \mapsto H_V$ is the Hilbert--Schmidt orthogonal
projection, on traceless operators, onto the subspace with both
partial traces zero.
It follows that
\begin{equation}\label{eq:signal-properties}
\Tr_BH_V=\Tr_SH_V=0,\quad \E H_V=0,\quad
\norm{H_V}_2\le\sqrt N,\quad \norm{H_V}_\infty\le3.
\end{equation}
We set $t=1/6$. Then $I_N+tH_V\succeq I_N/2$ for every $V$.

\paragraph{The hard ensembles.}
Assign masses $p_R$, $p_S$, and $p_D$ to the three sectors,
satisfying $p_R+p_S+p_D=1$. We choose the signal mass $p_S$
to enforce the separation $\eps_H$, and subsequently optimize the
decoy mass $p_D$ to maximize the lower bound.
Let $P_R$, $P_S$, and $P_D$ be the orthogonal
projectors onto the sectors. Define
\begin{equation}
 \zeta_A=(p_R/d_R)P_R+(p_S/d_S)P_S+(p_D/d_D)P_D.
\end{equation}
We extend $H_V$ by zero to $A\otimes B$. For an independent Haar-random
$U\in U(d_A)$, we define
\begin{align}
 \rho_0(U)&=(U\zeta_AU^\dagger)\otimes I_B/d_B,\label{eq:hard-null}\\
 \rho_1(U,V)&=\rho_0(U)
       +\frac{p_St}{N}(U\otimes I_B)H_V(U^\dagger\otimes I_B).
 \label{eq:hard-alt}
\end{align}
Positivity follows sector by sector from $I_N+tH_V\succeq0$.
The local centering \eqref{eq:local-projection} implies,
for both hypotheses,
\begin{equation}\label{eq:hard-marginals}
 (\rho_x)_A=U\zeta_AU^\dagger,\qquad (\rho_x)_B=I_B/d_B.
\end{equation}
Thus, for every $U$ and $V$, the state $\rho_0(U)$ is a product state;
moreover,
\[
\rho_0(U)
=
(\rho_1)_A \otimes (\rho_1)_B.
\]
The role of $U$ is to conceal the decomposition into the signal
and the decoy sectors. The unitary $V$ determines the perturbation
within the signal sector.

\paragraph{Haar concentration.}
We use the following standard consequence of the log-Sobolev inequality
for Haar measure throughout the proof.
\begin{proposition}[{\citep[Theorem 3.9]{meckesHaarNotes}}]
\label{prop:haar-concentration}
Let $U \in U(k)$ be Haar-randomly distributed, and let
$f:U(k)\to\mathbb R$ be $L$-Lipschitz with respect to the
unnormalized Hilbert--Schmidt metric.
Then, for universal constants $C,c>0$,
\begin{equation}\label{eq:haar-concentration}
 \E\exp\{z(f-\E f)\}
 \le \exp(Cz^2L^2/k),
 \qquad z\in\mathbb R,
\end{equation}
and, consequently,
\[
 \Prob\{\abs{f-\E f}\ge x\}
 \le 2\exp(-ckx^2/L^2),
 \qquad x\ge 0.
\]
\end{proposition}

\paragraph{Hellinger distance promise.}
Since $\rho_0(U)$ is the product of the marginals of
$\rho_1(U,V)$, we need to lower-bound the Hellinger
distance between these two states.
By unitary invariance of the Hellinger distance,
\[
 \HH(\rho_1(U,V),\rho_0(U))
 =
 \HH\left(
 \zeta_A\otimes\frac{I_B}{d_B}+\frac{p_St}{N}H_V,\,
 \zeta_A\otimes\frac{I_B}{d_B}
 \right),
\]
\emph{i.e.}, the distance does not depend on the
orientation $U$ of the sector decomposition.
The two unrotated states differ only in the signal block,
on which the unperturbed state is proportional to the identity.
Consequently,
\begin{align}
 \HH(\rho_1,\rho_0)
 &=\frac{p_S}{N}
   \Tr\left[\left(\sqrt{I_N+tH_V}-I_N\right)^2\right]
   \notag\\
 &\ge\frac{p_St^2}{(1+\sqrt{3/2})^2}
       \frac{\Tr H_V^2}{N},
 \label{eq:h-promise-hard}
\end{align}
where the inequality follows from the scalar identity
$(\sqrt{1+x}-1)^2=x^2/(1+\sqrt{1+x})^2$
and the bound $t\norm{H_V}_\infty\le1/2$.

To establish a Hellinger distance of order $p_St^2$
with high probability, it therefore suffices to show
that the normalized signal energy (squared Hilbert-Schmidt norm)
\[
f(V)=\frac{1}{N}\Tr H_V^2
\]
is bounded below by a positive constant. We establish
this lower bound by computing the expectation of $f(V)$ using 
the isotropy of Haar conjugation and then applying Haar concentration.

By irreducibility of the adjoint representation on the
$(N^2-1)$-dimensional real Hilbert space of traceless
Hermitian matrices, the second-moment operator of
$X_V=VGV^\dagger$ is proportional to the identity.
The resulting scalar agrees with the second-order unitary
integration formula \citep[Corollary 2.4]{collins2006integration}.
Specifically, for any traceless Hermitian matrices $X,Y$,
\begin{equation}\label{eq:2nd-moment-haar}
 \E_V\big[\Tr(XX_V)\Tr(YX_V)\big]
 =
 \frac{\norm{G}_2^2}{N^2-1}\Tr(XY).
\end{equation}
Let $\{F_a\}_{a=1}^{m}$ be a Hilbert--Schmidt orthonormal
basis of the space of Hermitian matrices with both
partial traces equal to zero, where
$m=(d_S^2-1)(d_B^2-1)$.
Since $H_V$ is the orthogonal projection of $X_V$
onto this space, we have
\[
H_V=\sum_{a=1}^{m}\Tr(F_aX_V)F_a,
\qquad
\Tr H_V^2=\sum_{a=1}^{m}\Tr(F_aX_V)^2.
\]
Applying the second-moment identity \eqref{eq:2nd-moment-haar}
to each basis element and using $\norm{G}_2^2=N$, we obtain
\begin{align}
\E f(V)
&=\frac{1}{N}\sum_{a=1}^{m}
\E_V\big[\Tr(F_aX_V)^2\big]\notag\\
&=\frac{m}{N^2-1}
=\frac{(d_S^2-1)(d_B^2-1)}{d_S^2d_B^2-1}
\ge\frac35.
\label{eq:signal-energy}
\end{align}

To apply the Haar concentration bound, we estimate
the Lipschitz constant of $f$.
By contractivity of the orthogonal projection in
the Hilbert--Schmidt norm,
\begin{align}
 \abs{f(V)-f(W)}
 &\le\frac{1}{N}(\norm{H_V}_2+\norm{H_W}_2)
                \norm{H_V-H_W}_2\notag\\
 &\le\frac{2}{\sqrt N}
       \norm{VGV^\dagger-WGW^\dagger}_2\notag\\
 &\le\frac{4}{\sqrt N}\norm{V-W}_2,
\end{align}
where the last inequality uses $\norm{G}_\infty=1$.
The Haar concentration bound \eqref{eq:haar-concentration}
therefore implies that the event
\begin{equation}\label{eq:good-signal}
 \mathcal G=\{f(V)\ge3/10\}
\end{equation}
holds with probability at least $1-2e^{-cN^2}$.

Combining this with \eqref{eq:h-promise-hard}, we obtain
that for all $V\in\mathcal G$,
\[
 \HH(\rho_1,\rho_0)\ge c_Hp_St^2,
 \qquad
 c_H=\frac{3}{10(1+\sqrt{3/2})^2}.
\]
Since $t$ is an absolute constant, we can enforce the
Hellinger promise by choosing the signal mass proportional
to $\eps_H$. Specifically, we take
\begin{equation}\label{eq:signal-mass}
 p_S=\frac{\eps_H}{c_Ht^2},
 \qquad
 0<\eps_H\le\eps_{H,0}:=\frac{c_Ht^2}{16}.
\end{equation}

We condition the alternative ensemble on $\mathcal G$,
so that every alternative satisfies the Hellinger promise.
During the proof of indistinguishability we, however, choose to
work with the unconditioned ensemble in order to preserve Haar moment
identities. Conditioning changes the averaged $n$-copy
state by at most
\[
\td(M_1^{(n)},M_{1\mid\mathcal G}^{(n)})
\le\Prob(\mathcal G^c)
\le2e^{-cN^2},
\]
as follows from convexity of the trace distance.
The resulting error is exponentially small in $N^2$,
independently of the number of copies $n$.

\subsection{Reduction to the signal and decoy sectors}

Recall $u=p_S+p_D$ and $\theta=p_S/u$. We reveal the projector
$UP_RU^\dagger$ to the tester. Both hypotheses are block diagonal
with respect to this projector and its complement, so the tester can
measure this decomposition on every copy without disturbing the state.
The number of copies in the complement is distributed as
\begin{equation}\label{eq:binomial-thinning}
J\sim\operatorname{Bin}(n,u)
\end{equation}
under both hypotheses.

Conditional on the revealed projector, the orientation of the
signal and decoy sectors within the complement of dimension $d=d_S+d_D$
is Haar random. Reusing $U$ to denote this orientation, denote
\begin{equation}\label{eq:reduced-null}
p=\frac{\theta}{d_S},
\qquad 
q=\frac{1-\theta}{d_D},
\qquad
\eta_U=pP_{S,U}+qP_{D,U}
      =pI_d+(q-p)P_{D,U}.
\end{equation}
The states on the informative sectors, after normalization, are
\begin{equation}\label{eq:reduced-states}
\omega_{0,U}=\eta_U\otimes I_B/d_B,\qquad
\omega_{1,U,V}=\omega_{0,U}+\frac{\theta t}{N}H_{V,U},
\end{equation}
where
$H_{V,U}=(U\otimes I_B)H_V(U^\dagger\otimes I_B)$.

For each $J$, we define the averaged states
\[
\mathcal N_0^{(J)}=\E_U\omega_{0,U}^{\otimes J},
\qquad
\mathcal N_1^{(J)}=\E_{U,V}\omega_{1,U,V}^{\otimes J}.
\]

Let $P_{R,U}=UP_RU^\dagger$ be the revealed projector.
Conditional on $P_{R,U}$ and the positions of the $J$
retained copies, the averaged state takes the form, 
up to a permutation of the registers,
\[
M_{b\mid P_{R,U},J}^{(n)}
=
\left(
\frac{P_{R,U}}{d_R}\otimes\frac{I_B}{d_B}
\right)^{\otimes(n-J)}
\otimes\mathcal N_b^{(J)}.
\]
Thus, the reference copies do not contribute to
the distinguishability of the two hypotheses.
Since the revealed projector and the retained positions
have the same distribution under both hypotheses,
by convexity of trace distance,
\begin{equation}\label{eq:reference-transfer}
\td(M_0^{(n)},M_1^{(n)})
\le
\E_{J\sim\operatorname{Bin}(n,u)}
\td(\mathcal N_0^{(J)},\mathcal N_1^{(J)}).
\end{equation}
Thus, it suffices to bound the trace distance between the
reduced ensembles.

Following the mass optimization in the technical overview,
\eqref{eq:overview-mass-balance}, we choose
\begin{equation}\label{eq:mass-choice}
u=\min\{1/2,Lp_S\sqrt{d_A/d_B}\},\qquad
p_D=u-p_S,\qquad p_R=1-u,
\end{equation}
where $L\ge8$ is a fixed universal constant.
Since $p_S\le1/16$ and $d_A\ge d_B$, we have
$u\ge8p_S$, $p_R\ge1/2$, and $0<\theta\le1/8$.
Since $d_D=d_S$, then $q>p$.

\subsection{Indistinguishability of retained ensembles}\label{sec:retained-indistinguishability}

By \eqref{eq:reference-transfer}, it remains to bound
the trace distance between the averaged retained states
$\mathcal N_0^{(J)}$ and $\mathcal N_1^{(J)}$.
We will show that these states are indistinguishable
provided that
\[
J\le c_0d_D^2,
\qquad
J\theta^2t^2\le c_2d_S d_B,
\]
for sufficiently small universal constants $c_0,c_2>0$.
We expand $\mathcal N_1^{(J)} - \mathcal N_0^{(J)}$ and exploit local
centering to separate the contributions of different subsets of copies.
After that, we quantify the suppression of each contribution 
by the hidden decoy sector by deriving a suitable operator inequality, 
which is our main technical step.

\paragraph{Perturbation expansion.}

Our indistinguishability argument is inspired by the
lower-bound technique of \citet[Section~4]{chen2026quantum},
which combines a perturbation expansion of tensor powers
with operator inequalities for positive reference operators
associated with individual terms of the expansion.

For integers $\ell\ge1$, define the signal moments and denote 
the difference of the averaged states by
\begin{equation}\label{eq:signal-moments}
\Delta_J=\mathcal N_1^{(J)}-\mathcal N_0^{(J)},\qquad
K_\ell :=\E_V H_V^{\otimes\ell}.
\end{equation}
In particular, $K_1=0$ by \eqref{eq:signal-properties}.

Expanding the tensor powers of the retained states
$\omega_{0,U}$ and $\omega_{1,U,V}$ in \eqref{eq:reduced-states},
we obtain
\begin{equation}\label{eq:insertion-expansion}
\begin{gathered}
\Delta_J
=
\sum_{\varnothing \ne T\subseteq[J]}t^{\abs T}E_T,
\\
E_T
:=
\left(\frac{\theta}{N}\right)^{\abs T}
\E_U\left[
K_{\abs T,U}^{(T)}
\otimes
\bigotimes_{i\notin T}\omega_{0,U}^{(i)}
\right],
\qquad
K_{\abs T,U}^{(T)}
:=
\E_V\left[\bigotimes_{i\in T}H_{V,U}^{(i)}\right].
\end{gathered}
\end{equation}
Here $K_{\abs T,U}^{(T)}$ is the rotated signal moment
$K_{\abs T}$ acting on the copies indexed by $T$,
embedded into the corresponding signal supports.
We refer to the positions in $T$ as marked positions.
Since $K_1=0$, the terms with a single marked position
vanish.

To bound the trace norm of $\Delta_J$, we will control
the contribution $\Tr(FE_T)$ of each term to the
expectation of an arbitrary Hermitian observable $F$.

\paragraph{Orthogonality on $B$ registers.}
Local centering makes the operators $E_T$ for distinct subsets $T$
mutually orthogonal. To exploit this structure, we use the conditional
expectation projections of the quantum Hoeffding decomposition on
the $B$ registers \citep[Theorem 5.6]{guta2010quantum}.

For each $i\in[J]$, define the normalized partial-trace map
\[
\mathcal E_i(F)=\frac{I_{B_i}}{d_B}\otimes\Tr_{B_i}F,
\]
where the tensor factors are considered to be 
restored to their original ordering.
These maps are commuting, Hermiticity-preserving idempotents.
For any PSD operator of the form
\[
Q=Q_A\otimes(I_B/d_B)^{\otimes J},
\]
they are orthogonal projections with respect to the positive
semidefinite sesquilinear form
\[
\langle F,G\rangle_Q=\Tr(F^\dagger GQ).
\]
Indeed, partial-trace duality and the identity factor on $B_i$ give
$\langle\mathcal E_i(F),G\rangle_Q
=\langle F,\mathcal E_i(G)\rangle_Q$, hence
$\langle\mathcal E_i(F),(\mathrm{id} - \mathcal{E}_i)G\rangle_Q
=\langle F,\mathcal E_i(\mathrm{id} - \mathcal{E}_i)(G)\rangle_Q = 0$

For every $T\subseteq[J]$, define
\begin{equation}\label{eq:fourier-components}
 F_T=\prod_{i\in T}(\id-\mathcal E_i)
             \prod_{i\notin T}\mathcal E_i(F).
\end{equation}
Expanding $\prod_i[\mathcal E_i+(\id-\mathcal E_i)]$, we get
$F=\sum_{T\subseteq[J]}F_T$. If $T\ne T'$, then at some position
one component lies in the range of $\mathcal E_i$ and the other in
its kernel. They are therefore orthogonal with respect to the above
form. Hence, for Hermitian $F$, 
\begin{equation}\label{eq:parseval}
 \sum_{T\subseteq[J]}\Tr(F_TQF_T)=\Tr(FQF).
\end{equation}

By local centering of the perturbation on each marked $B_i$ and the
identity factor of the null state on each unmarked $B_i$,
\[
 \mathcal E_i(E_T)= \mathbf{1}\{i\in T\} E_T.
\]
Partial-trace duality leads to
$\Tr(F_{T'}E_T)=0$ for $T'\ne T$, hence
\begin{equation}\label{eq:selection}
\Tr(FE_T)=\Tr(F_TE_T).
\end{equation}
Using the perturbation expansion \eqref{eq:insertion-expansion},
we obtain
\begin{equation}\label{eq:orthogonal-expansion}
 \Tr(F\Delta_J)=
 \sum_{\substack{T\subseteq[J]\\\abs T\ge2}}
 t^{\abs T}\Tr(F_TE_T).
\end{equation}
Thus, if we can establish individual bounds of the form
\begin{equation}\label{eq:target-insertion-bound}
 \abs{\Tr(F_TE_T)}^2\le a_{\abs T}\Tr(F_TQF_T),
\end{equation}
then Cauchy--Schwarz inequality over the subsets and \eqref{eq:parseval}
yields
\begin{equation}\label{eq:orthogonal-sum-bound}
\abs{\Tr(F\Delta_J)}^2
\le \Tr(FQF)\sum_{\ell=2}^J\binom J\ell t^{2\ell}a_\ell.
\end{equation}
It remains to obtain sufficiently
small coefficients $a_{\ell}$.

\paragraph{Bound on individual contributions.}
We first derive a bound for an arbitrary Hermitian observable $F$,
which we will subsequently apply to its component $F_T$.

Associate with each marked set $T$
the positive reference operator
\begin{equation}\label{eq:marked-reference}
 \Gamma_{U,T}=
 \bigotimes_{i\in T}
 \left[\frac{\theta}{N}
       (P_{S,U}\otimes I_B)\right]^{(i)}
 \otimes
 \bigotimes_{i\notin T}\omega_{0,U}^{(i)},
\end{equation}
as in the approach employed in \cite{chen2026quantum}.
This is the unnormalized null state obtained by restricting
the marked copies to the signal sector.
In particular, $\Tr\Gamma_{U,T}=\theta^{\abs T}$.

Let $Y_{U,T}$ act as the rotated signal moment $K_{\abs T}$
on the marked signal supports and as the identity on the
unmarked copies, extended by zero outside the marked
signal supports. Then
\begin{equation}\label{eq:insertion-factorization}
E_T=\E_U
\Gamma_{U,T}^{1/2}Y_{U,T}\Gamma_{U,T}^{1/2}.
\end{equation}
Denote $\overline\Gamma_T=\E_U\Gamma_{U,T}$ and
\[
\Phi_T=\E_U
\Gamma_{U,T}^{1/2}Y_{U,T}^2\Gamma_{U,T}^{1/2}.
\]
Since $P_{S,U}\otimes I_B$ acts as the identity on the marked signal
support, and from cyclicity and tensor-product factorization of the trace,
it follows that
\[
\begin{aligned}
\Tr\Phi_T
&=\E_U\Tr(\Gamma_{U,T}Y_{U,T}^2)\\
&=\left(\frac{\theta}{N}\right)^{\abs T}
\E_U\Tr\!\left[\left(K_{\abs T,U}^{(T)}\right)^2\right]
=\theta^{\abs T}\frac{\Tr K_{\abs T}^2}{N^{\abs T}}.
\end{aligned}
\]
Cauchy--Schwarz inequality for
Hilbert--Schmidt inner product, followed by
Cauchy--Schwarz inequality over $U$, provides
\begin{align}\label{eq:reference-cs}
\abs{\Tr(FE_T)}^2
&\le
\Tr(F\overline\Gamma_TF)\Tr\Phi_T \notag\\
&=\theta^{\abs T}
\Tr(F\overline\Gamma_TF)
\frac{\Tr K_{\abs T}^2}{N^{\abs T}}.
\end{align}
To obtain a bound of the form \eqref{eq:target-insertion-bound}
with quadratic suppression in $\theta$, we need to gain another
factor of order $(C\theta)^{\abs T}$ by comparing
$\overline\Gamma_T$ with the averaged null state.
This is where the presence of the decoy sector becomes
essential.

\paragraph{Concealing the signal sector.}

Since the null state is a product with a maximally mixed
state on $B$, it suffices to establish the corresponding 
operator inequality on the $A$ registers. Recall that
$\omega_{0,U}=\eta_U\otimes I_B/d_B$ and define
\begin{align}\label{eq:marked-moment}
\overline\eta_J
&=\E_U\eta_U^{\otimes J},\notag\\
\overline\eta_{J,T}^{S}
&=\E_U\left[
\bigotimes_{i\in T}pP_{S,U}^{(i)}
\otimes
\bigotimes_{i\notin T}\eta_U^{(i)}
\right].
\end{align}
By construction,
\begin{equation}\label{eq:reference-moments}
 \overline\Gamma_T
 =\overline\eta_{J,T}^{S}
  \otimes(I_B/d_B)^{\otimes J}.
\end{equation}
Similarly,
\[
 \mathcal N_0^{(J)}
 =\overline\eta_J\otimes(I_B/d_B)^{\otimes J}.
\]

We seek an operator inequality of the form
\[
 \overline\eta_{J,T}^{S}
 \preceq (C\theta)^{\abs T}\overline\eta_J.
\]
Such an inequality has a probabilistic interpretation.
For any measurement outcome associated with a positive
operator $F$, the conditional probability that all copies
indexed by $T$ originate from the signal sector is
\[
\frac{\Tr(F\overline\eta_{J,T}^{S})}
     {\Tr(F\overline\eta_J)}
\le (C\theta)^{\abs T}.
\]
Thus, a collective measurement can increase the prior
probability $\theta^{\abs T}$ of this event by at most
a constant factor per marked copy.

We establish the desired inequality on Schur--Weyl
sectors whose Young diagrams have sufficiently few rows
relative to the dimension $d_D$ of the decoy sector.
The motivation for this restriction is that the number
of rows reflects the antisymmetry of the corresponding
sector: a sector with more than $d_D$ rows cannot be
supported entirely on the decoy subspace.
We subsequently show that the number of rows is typically
of order at most $\sqrt J$, so this restriction discards
only exponentially small probability mass when
$J\le c_0d_D^2$. This is the source of the first cutoff in
\eqref{eq:retained-regimes}.

Let $\Pi_h$ be the sum of the Schur--Weyl isotypic
projectors on the $J$ retained $A$ registers whose Young diagrams have at most
$h<d_D$ rows. Since $\Pi_h$ is a sum of Schur--Weyl isotypic
projectors, it commutes with every permutation operator
on the $J$ tensor registers, and hence with every
element of the algebra generated by these operators.

\begin{lemma}[Marked-occupation domination]\label{lem:marked}
For $0\le h<d_D$ and $q>p$, define
\begin{equation}\label{eq:beta}
 L_h=1+\frac{d_S}{d_D-h+1},\qquad
 \beta_h=\frac{pL_h}{q-p+pL_h}.
\end{equation}
For every $J\ge0$ and every $T\subseteq[J]$,
\begin{equation}\label{eq:marked-domination}
 \Pi_h\overline\eta_{J,T}^{S}\Pi_h
 \preceq\beta_h^{\abs T}\Pi_h\overline\eta_J\Pi_h.
\end{equation}
For $d_D=d_S$, $h=\lfloor d_D/2\rfloor$, and
$\theta\le1/8$, we have $\beta_h\le4\theta$.
\end{lemma}

\begin{proof}
For $K\subseteq[J]$, define
\[
\overline{\eta}_K=\E_U\left[
\bigotimes_{i\in K}\eta_U^{(i)}
\otimes
\bigotimes_{i\notin K}I^{(i)}
\right].
\]
Since $pP_{S,U}\preceq pI$, we have
\[
\overline\eta_{J,T}^{S}
\preceq p^{\abs T}\overline{\eta}_{T^c},
\qquad
\overline\eta_J=\overline{\eta}_{[J]}.
\]
Our strategy is to compare $\overline{\eta}_{T^c}$
with $\overline{\eta}_{[J]}$ by successively inserting
the marginal state $\eta_U$ at positions in $T$.
It suffices to establish that, for every
$K\subseteq[J]$ and $j \notin K$,
\begin{equation}\label{eq:marginal-insertion}
\Pi_h \overline{\eta}_{K\cup\{j\}}\Pi_h
\succeq
\left(p+\frac{q-p}{L_h}\right)
\Pi_h \overline{\eta}_K\Pi_h.
\end{equation}

\medskip
\noindent\emph{Reduction to Haar projector moments.}
Let $\overline P_{D,M}$ denote the Haar projector
moment on the positions in $M\subseteq[J]$,
tensored with identities elsewhere.
Using $\eta_U=pI+(q-p)P_{D,U}$, we expand
\[
\overline{\eta}_K
=\sum_{M\subseteq K}
p^{\abs K-\abs M}(q-p)^{\abs M}
\overline P_{D,M}.
\]
Separating the terms according to whether the new
position $j$ carries a decoy projector, we obtain
\begin{align}
 \overline{\eta}_{K\cup\{j\}}
 &=p\overline{\eta}_K
 \notag\\
 &\quad+(q-p)\sum_{M\subseteq K}
 p^{\abs K-\abs M}(q-p)^{\abs M}
 \overline P_{D,M\cup\{j\}}.
\end{align}
Since $q>p$, all coefficients in this expansion
are nonnegative.
Consequently, to establish
\eqref{eq:marginal-insertion}, it suffices to show
that, for every $M\subseteq[J]$ and $j\notin M$,
\begin{equation}\label{eq:projector-insertion}
 \Pi_h \overline P_{D,M\cup\{j\}}\Pi_h
 \succeq
 L_h^{-1}\Pi_h \overline P_{D,M}\Pi_h.
\end{equation}

\medskip
\noindent\emph{Insertion of a Haar-random projector.}
Let $P_U=P_{D,U}$ be a Haar-random rank-$d_D$
projector in $\C^d$, where $d=d_S+d_D$, and denote
\[
 \overline P_D^{(m)}=\E_U P_U^{\otimes m},
 \qquad
 \overline P_D^{(0)}=1.
\]
The projector-moment identity of
\citet[Proposition 3.2]{fanizza2026spectrum} gives
\begin{equation}\label{eq:jm-identity}
 \overline P_D^{(m)}
 =\prod_{j=1}^m\frac{d_D+\mathsf J_j}{d+\mathsf J_j}
 =\overline P_D^{(m-1)}
 \frac{d_D+\mathsf J_m}{d+\mathsf J_m},
\end{equation}
where $\overline P_D^{(m-1)}$ is tensored with the
identity at the new position, and
\[
 \mathsf J_1=0,\qquad
 \mathsf J_j=\sum_{i<j}\mathrm{SWAP}_{i,j}
\]
are the mutually commuting Jucys--Murphy operators.
In a Young-tableau basis, their eigenvalues are the
contents of the corresponding boxes, given by the
column index minus the row index
\citep{Sagan2001,ceccherini2010representation}.

On a Schur--Weyl sector corresponding to a Young diagram
with at most $h$ rows, every subdiagram arising along
the restriction chain also has at most $h$ rows.
Consequently, every relevant box content $x$ satisfies
$x\ge1-h$.
Since the function $(d_D+x)/(d+x)$ is increasing for
$x>-d$, we obtain
\[
 \frac{d_D+x}{d+x}
 \ge\frac{d_D-h+1}{d-h+1}
 =L_h^{-1}.
\]
Thus, on the range of $\Pi_h$, the Jucys--Murphy factor
in \eqref{eq:jm-identity} is bounded below by $L_h^{-1}$.

Relabeling the tensor positions gives
\eqref{eq:projector-insertion}.
Here we use that $\overline P_{D,M}$ commutes with
the Jucys--Murphy factor associated with the insertion,
and both operators commute with $\Pi_h$.
Hence the spectral lower bound on the insertion factor
can be multiplied by the positive operator
$\overline P_{D,M}$.

\medskip
\noindent\emph{Completing the proof.}
Substituting \eqref{eq:projector-insertion} into the
expansion of $\overline{\eta}_{K\cup\{j\}}$ yields
\begin{align}
 \Pi_h\overline{\eta}_{K\cup\{j\}}\Pi_h
 &\succeq
 p\Pi_h\overline{\eta}_K\Pi_h
 \notag\\
 &\quad+\frac{q-p}{L_h}\sum_{M\subseteq K}
 p^{\abs K-\abs M}(q-p)^{\abs M}
 \Pi_h\overline P_{D,M}\Pi_h
 \notag\\
 &=\left(p+\frac{q-p}{L_h}\right)
 \Pi_h\overline{\eta}_K\Pi_h,
\end{align}
establishing \eqref{eq:marginal-insertion}.

Starting from $K=T^c$ and successively inserting
all positions in $T$, we obtain
\[
\Pi_h\overline\eta_J\Pi_h
\succeq
\left(p+\frac{q-p}{L_h}\right)^{\abs T}
\Pi_h\overline{\eta}_{T^c}\Pi_h.
\]
Combining this with
$\overline\eta_{J,T}^{S}
\preceq p^{\abs T}\overline{\eta}_{T^c}$
gives
\[
\Pi_h\overline\eta_{J,T}^{S}\Pi_h
\preceq
\left(\frac{p}{p+(q-p)/L_h}\right)^{\abs T}
\Pi_h\overline\eta_J\Pi_h,
\]
which proves \eqref{eq:marked-domination}.

Finally, for $d_D=d_S$ and $h=\lfloor d_D/2\rfloor$,
we have $L_h\le3$.
Recalling that $p=\theta/d_S$ and
$q=(1-\theta)/d_D$, we obtain
\[
\beta_h
 =\frac{\theta L_h}{1-2\theta+\theta L_h}
 \le\frac{3\theta}{1-2\theta}
 \le4\theta,
\]
where the last inequality uses $\theta\le1/8$.
\end{proof}

\paragraph{Typical Schur--Weyl sectors.}
Having established the marked-occupation domination
inequality on the range of $\Pi_h$, we now show that
this restriction retains almost all of the probability
mass of both averaged hypotheses.
We use the correspondence between the Schur--Weyl distribution and
the shapes generated by the Robinson--Schensted--Knuth (RSK) algorithm
\citep{knuth1970permutations}, as described by
\citet[Section~2]{odonnell2016efficient}.

\begin{proposition}[RSK characterization of the Schur--Weyl
distribution {\citep{Sagan2001,keyl2001spectrum,odonnell2016efficient}}]
\label{prop:schur-rsk}
Let $\eta$ be a density matrix on $\C^d$ with eigenvalues
$\alpha_1,\ldots,\alpha_d$, and let $\lambda\vdash J$
be the Young diagram obtained by weak Schur sampling
of $\eta^{\otimes J}$.
Its distribution is given by
\[
\Prob(\lambda)=f^\lambda
s_\lambda(\alpha_1,\ldots,\alpha_d),
\]
where $f^\lambda$ is the dimension of the irreducible
representation of the symmetric group indexed by
$\lambda$, and $s_\lambda$ is the corresponding
Schur polynomial.

Equivalently, $\lambda$ has the same distribution as
the shape obtained by applying the RSK algorithm to
a random word $X_1,\ldots,X_J$ of independent letters
drawn from $[d]$ according to
\[
 \Prob(X_i=a)=\alpha_a.
\]
By Schensted's subsequence theorem \citep{schensted1961longest},
the number of rows $\ell(\lambda)$ has the same distribution as the
length of the longest strictly decreasing subsequence of this word.
\end{proposition}

\begin{proposition}[Typical Schur--Weyl sector weight]
\label{prop:typical-sector-weight}
Let $h=\lfloor d_D/2\rfloor$. There are universal constants
$c_0,c_1>0$ such that, for $J\le c_0d_D^2$,
\begin{equation}\label{eq:typical-sector-weight}
\Tr\left[
\mathcal N_b^{(J)}(\Pi_h\otimes I_{B^J})
\right]
\ge 1-e^{-c_1d_D},
\qquad b\in\{0,1\},
\end{equation}
\end{proposition}

\begin{proof}
Since both averaged hypotheses have the same $A^J$
marginal $\overline\eta_J$ by \eqref{eq:signal-properties},
the discarded mass under either hypothesis is exactly
\[
 \gamma_h:=\Tr[\overline\eta_J(I-\Pi_h)]
 =1-\Tr[\mathcal N_b^{(J)}(\Pi_h\otimes I_{B^J})],
 \qquad b\in\{0,1\}.
\]
It thus suffices to bound $\gamma_h$.

By \cref{prop:schur-rsk}, the probability that a
Schur--Weyl measurement on $\eta_U^{\otimes J}$
returns a Young diagram with more than $h$ rows is
\begin{align}
&\Tr[\eta_U^{\otimes J}(I-\Pi_h)]
\notag\\
&\quad=
\Prob\left\{
\exists\,1\le i_1<\cdots<i_{h+1}\le J:
X_{i_1}>\cdots>X_{i_{h+1}}
\right\},
\end{align}
where the letters are drawn independently from the
eigenvalue distribution of $\eta_U$.

For any fixed choice of $h+1$ positions, exchangeability
of the letters implies that, conditional on their being
distinct, all $(h+1)!$ relative orderings are equally
likely. Consequently,
\begin{align}
\Prob(X_{i_1}>\cdots>X_{i_{h+1}})
&=
\frac{\Prob(X_{i_1},\ldots,X_{i_{h+1}}
            \text{ are distinct})}{(h+1)!}
\notag\\
&\le\frac{1}{(h+1)!}.
\end{align}
Taking a union bound over all $\binom{J}{h+1}$ choices
of positions gives we get
\[
\Tr[\eta_U^{\otimes J}(I-\Pi_h)]
\le\frac{\binom J{h+1}}{(h+1)!}.
\]
Since this bound holds uniformly in $U$, averaging over
$U$ yields
\begin{equation}\label{eq:schur-tail}
\gamma_h
\le\frac{\binom J{h+1}}{(h+1)!}
\le\left(\frac{e^2J}{(h+1)^2}\right)^{h+1},
\end{equation}
where we used the standard bounds on the binomial
coefficient and the factorial.
For $J<h+1$, the discarded probability mass is zero.

Taking $h=\lfloor d_D/2\rfloor$ and using
$h+1\ge d_D/2$, we obtain
\[
 \gamma_h
 \le
 \left(\frac{4e^2J}{d_D^2}\right)^{h+1}.
\]
Thus, for $J\le c_0d_D^2$ with
$c_0=1/(16e^2)$, we have
\[
 \gamma_h\le
 \left(\frac14\right)^{h+1}
 \le e^{-c_1d_D},
 \qquad c_1=\log 2.
\]
\end{proof}

We have thus shown that the marked-occupation domination
inequality holds on a subspace carrying all but
exponentially small probability mass of either hypothesis,
provided that $J\le c_0d_D^2$.
This establishes the first of the two copy cutoffs.

\paragraph{Applying marked-occupation domination.}
We now take $h=\lfloor d_D/2\rfloor$, let
$\Pi=\Pi_h\otimes I_{B^J}$, and define the compressed averaged null state
\begin{equation}\label{eq:compressed-null}
 Q=\Pi\mathcal N_0^{(J)}\Pi
  =(\Pi_h\overline\eta_J\Pi_h)\otimes(I_B/d_B)^{\otimes J}.
\end{equation}
By \eqref{eq:reference-moments} and \cref{lem:marked},
\[
 \Pi\overline\Gamma_T\Pi\preceq\beta_h^{\abs T}Q,
 \qquad \beta_h\le4\theta.
\]
Consequently, for any Hermitian $F=\Pi F\Pi$, the bound
\eqref{eq:reference-cs} gives
\begin{align}
 \abs{\Tr(FE_T)}^2
 &\le(\beta_h\theta)^{\abs T}
       \Tr(FQF)\frac{\Tr K_{\abs T}^2}{N^{\abs T}}
       \notag\\
 &\le(4\theta^2)^{\abs T}
       \Tr(FQF)\frac{\Tr K_{\abs T}^2}{N^{\abs T}}.
 \label{eq:tester-cs}
\end{align}
This is the desired quadratic suppression in the relative signal mass.
Since $\Pi$ acts only on the $A$ registers, $F=\Pi F\Pi$ implies
$F_T=\Pi F_T\Pi$ for every component in \eqref{eq:fourier-components}.
Thus \eqref{eq:target-insertion-bound} holds for these components with
\begin{equation}\label{eq:a-ell-coefficient}
a_\ell=(\beta_h\theta)^\ell\frac{\Tr K_\ell^2}{N^\ell}.
\end{equation}

\paragraph{Summing all perturbation orders.}
Let $F=F^\dagger=\Pi F\Pi$ with $\norm F_\infty\le1$.
Since $\Tr(FQF)=\Tr(QF^2)\le\Tr Q\le1$, substituting 
\eqref{eq:a-ell-coefficient} into \eqref{eq:orthogonal-sum-bound} gives
\begin{equation}\label{eq:all-orders}
\abs{\Tr(F\Delta_J)}^2
\le\sum_{\ell=2}^J\binom J\ell
      \left(\frac{\beta_h\theta t^2}{N}\right)^\ell\Tr K_\ell^2.
\end{equation}
To control all orders simultaneously, we express the signal moment
norms as scalar moments of a Haar overlap, as in the quantum
Ingster--Suslina method \citep[Lemma 4.3]{odonnell2026instanceoptimal}.
For independent $V$ and $V'$, set $Z_{\rm ov}=\Tr(H_VH_{V'})$.
For every integer $\ell\ge1$, the tensor-trace identity gives
\begin{equation}\label{eq:moment-nonnegative}
\E Z_{\rm ov}^\ell=\Tr[(\E H_V^{\otimes\ell})^2]
                        =\Tr K_\ell^2\ge0,
\qquad \E Z_{\rm ov}=0.
\end{equation}
Using $\binom J\ell\le J^\ell/\ell!$ in \eqref{eq:all-orders},
and adding the remaining nonnegative expected terms of the exponential
series (which converges since $Z_{\rm ov}$ is bounded), we obtain
\begin{equation}\label{eq:mgf-reduction}
\abs{\Tr(F\Delta_J)}^2\le\E e^{\lambda Z_{\rm ov}}-1,
\qquad \lambda=J\beta_h\theta t^2/N.
\end{equation}

Condition on $V'$. Since the projection in \eqref{eq:local-projection}
is self-adjoint and fixes $H_{V'}$,
\begin{equation}
 Z_{\rm ov}=\Tr(VGV^\dagger H_{V'}).
\end{equation}
Since $G$ is traceless, Haar averaging gives
$\E_V[VGV^\dagger]=0$, and hence
$\E_V[Z_{\rm ov}\mid V']=0$ for every fixed $V'$. Furthermore,
\begin{align}
 \abs{\Tr[(VGV^\dagger-WGW^\dagger)H_{V'}]}
 &\le\norm{H_{V'}}_2\norm{VGV^\dagger-WGW^\dagger}_2\notag\\
 &\le2\sqrt N\norm{V-W}_2.
\end{align}
Equation~\eqref{eq:haar-concentration} yields, uniformly in $V'$,
\begin{equation}\label{eq:overlap-mgf}
 \E e^{\lambda Z_{\rm ov}}\le e^{C_Z\lambda^2}
 \qquad(\lambda\in\mathbb R).
\end{equation}
By trace-norm duality, taking the supremum over Hermitian contractions
supported on $\Pi$, and using $\beta_h\le4\theta$, we obtain from
\eqref{eq:mgf-reduction}
\begin{equation}\label{eq:compressed-distance}
 \tfrac12\norm{\Pi\Delta_J\Pi}_1
 \le\tfrac12\sqrt{\exp\left[C\left(\frac{J\theta^2t^2}{d_S d_B}\right)^2\right]-1}.
\end{equation}

\paragraph{Removing the restriction to the sectors with few rows.}
The bound \eqref{eq:compressed-distance} controls the trace distance
only on the retained Schur--Weyl sectors. To return to the original
averaged states, we use the gentle measurement lemma in its
unnormalized form.

\begin{lemma}[Gentle measurement lemma
{\citep[Lemma~9.4.2]{wilde2017quantum}}]\label{lem:gentle-measurement}
Let $\xi$ be a density operator and let $0\preceq\Lambda\preceq I$.
If $\Tr(\xi\Lambda)\ge1-\delta$ for $0\le\delta\le1$, then
\[
 \norm{\xi-\sqrt\Lambda\,\xi\sqrt\Lambda}_1\le2\sqrt\delta.
\]
\end{lemma}

Both averaged hypotheses discard mass $\gamma_h$ under the
projection $\Pi$, as has been established in \eqref{eq:typical-sector-weight}
and the definition of $\gamma_h$. Applying \cref{lem:gentle-measurement}
to each hypothesis and using the triangle inequality, we obtain
\begin{align}
\td(\mathcal N_0^{(J)},\mathcal N_1^{(J)})
&\le\tfrac12\norm{\Pi\Delta_J\Pi}_1+2\sqrt{\gamma_h}\notag\\
&\le\tfrac12\sqrt{\exp\left[C\left(
\frac{J\theta^2t^2}{d_Sd_B}\right)^2\right]-1}
      +2\sqrt{\gamma_h}.
\label{eq:reduced-distance}
\end{align}
The first term is small for $J\le c_2d_Sd_B/(\theta^2t^2)$ with a
sufficiently small universal $c_2>0$. By \eqref{eq:schur-tail}, the
second term is exponentially small for $J\le c_0d_D^2$. This establishes
the two cutoffs in \eqref{eq:retained-regimes}.

\subsection{Copy complexity in the two gap regimes}

Choose a sufficiently small universal $c_2>0$ and put
\begin{equation}\label{eq:retained-cutoff}
J_0=\left\lfloor c_2\min\left\{d_D^2,
                  \frac{d_S d_B}{\theta^2t^2}\right\}\right\rfloor.
\end{equation}
First choose $c_2$ small enough that the first term of
\eqref{eq:reduced-distance} is at most $1/24$ for $J\le J_0$, and
that the exponential tail following \eqref{eq:schur-tail} applies.
Next choose an absolute $d_0\ge12$ large enough that $2\sqrt{\gamma_h}\le1/24$
throughout the range, that $\Prob(\mathcal G^c)<1/12$, and that the
floor in \eqref{eq:retained-cutoff} loses at most a fixed factor.
These choices are uniform in $d_B\ge2$ and $\eps_H\le\eps_{H,0}$, since
$d_D,d_S=\Theta(d_A)$, $N=d_S d_B\ge2d_S$, and $\theta\le1/8$.
Then $\td(\mathcal N_0^{(J)},\mathcal N_1^{(J)})\le1/12$ for every $J\le J_0$.

If $nu\le J_0/12$, Markov's inequality gives
$\Prob\{J>J_0\}\le1/12$. By \eqref{eq:reference-transfer},
\begin{equation}
 \td(M_0^{(n)},M_1^{(n)})\le1/12+\Prob\{J>J_0\}\le1/6.
\end{equation}
Conditioning the alternative on $\mathcal G$ adds less than $1/12$,
so the promised mixtures have distance less than $1/3$. By
\eqref{eq:helstrom}, the required number of copies satisfies
\begin{align}\label{eq:general-lower}
N_H(d_A,d_B,\eps_H)
&=\Omega\left(\frac1u\min\left\{d_D^2,
      \frac{d_S d_B}{\theta^2t^2}\right\}\right)
\notag\\
&=\Omega\left(\min\left\{\frac{d_D^2}{u},
                        \frac{d_S d_B\,u}{p_S^2t^2}\right\}\right)
\notag\\
&=\Omega\left(\min\left\{\frac{d_A^2}{u},
                        \frac{d_A d_B\,u}{p_S^2}\right\}\right).
\end{align}
Here we used $d_D,d_S=\Theta(d_A)$ and the fixed amplitude $t=1/6$.

We now evaluate \eqref{eq:general-lower} at the choice of $u$ in
\eqref{eq:mass-choice}, which balances its two terms up to constants
whenever the constraint $u\le1/2$ does not bind.

\paragraph{High-precision regime.}
If $Lp_S\sqrt{d_A/d_B}\le1/2$, then
$u=Lp_S\sqrt{d_A/d_B}$. The two terms in \eqref{eq:general-lower}
are respectively
\[
 \frac1L\frac{d_A^{3/2}\sqrt{d_B}}{p_S},\qquad
 L\frac{d_A^{3/2}\sqrt{d_B}}{p_S}.
\]
As $L$ is constant and $p_S=\Theta(\eps_H)$, we obtain the lower bound
$\Omega\left(d_A^{3/2}\sqrt{d_B}/\eps_H\right)$.

\paragraph{Moderate-error regime.}
If $Lp_S\sqrt{d_A/d_B}\ge1/2$, then $u=1/2$ and
\eqref{eq:general-lower} becomes
\[
 N_H(d_A,d_B,\eps_H)
 =
 \Omega\left(\min\left\{d_A^2,\frac{d_A d_B}{p_S^2}\right\}\right).
\]
The saturation condition implies $d_A d_B/p_S^2\le4L^2d_A^2$,
so the bound is $\Omega(d_A d_B/\eps_H^2)$. In both cases we have
proved
\[
N_H(d_A,d_B,\eps_H)
=\Omega\left(\min\left\{
\frac{d_A^{3/2}\sqrt{d_B}}{\eps_H},
\frac{d_A d_B}{\eps_H^2}\right\}\right)
\]
for $d_A\ge d_0$ and $0<\eps_H\le\eps_{H,0}$, as required by
\eqref{eq:h-lower}. The two expressions are balanced at
$\eps_H\asymp\sqrt{d_B/d_A}$. Thus, the same three-sector construction 
establishes \eqref{eq:h-lower} throughout the small-separation range.
\bibliographystyle{plainnat}
\bibliography{references}
\clearpage
\appendix
\crefalias{section}{appendix}
\section{Hardness of Haar-random signal}
\label{app:haar-signal-hardness}

\begin{proof}[Proof of \cref{prop:haar-signal-hardness}]
We use the mixedness-testing argument of
\citet[Theorem 4.4]{odonnell2026instanceoptimal} with the locally
centered perturbation $H_V$.
The trace distance between two states is bounded
in terms of their chi-squared divergence as
\[
\td(\sigma,\rho)
\le \frac12\sqrt{\chi^2(\sigma,\rho)},
\]
where we use the convention
\[
\chi^2(\sigma,\rho)
=
\Tr\bigl[(\rho-\sigma)\sigma^{-1}(\rho-\sigma)\bigr].
\]
Since $\sigma_0$ is maximally mixed, the overlap identity of
\citet[Lemma 4.3]{odonnell2026instanceoptimal} gives
\[
\chi^2\left(
\sigma_0^{\otimes J},
\mathbb E_V[\sigma_1(V)^{\otimes J}]
\right)
=
\mathbb E_{V,V'}
\left(
1+\frac{t^2}{d_Sd_B}\Tr(H_VH_{V'})
\right)^J-1,
\]
where $V,V'$ are independent Haar unitaries.
Write $D=d_Sd_B$ and $X=\Tr(H_VH_{V'})$.
\Cref{prop:haar-concentration} gives a universal constant $C>0$ such that
\[
\mathbb E e^{\lambda X}\le e^{C\lambda^2}
\qquad (\lambda\in\mathbb R).
\]
Here $\mathbb E X=0$, since $\mathbb E_V H_V=0$.
The local-centering map in \eqref{eq:overview-centered-signal}
is an orthogonal projection in the Hilbert--Schmidt inner product,
so $\norm{H_V}_2\le\sqrt D$; consequently the concentration
constant is independent of the local dimensions.
Since $1+t^2X/D=D\Tr(\sigma_1(V)\sigma_1(V'))\ge0$,
the inequality $1+x\le e^x$ yields
\[
\chi^2\left(\sigma_0^{\otimes J},
\mathbb E_V[\sigma_1(V)^{\otimes J}]\right)
\le \exp\!\left(C\frac{J^2t^4}{D^2}\right)-1.
\]
Choosing $c>0$ so that $e^{Cc^2}-1\le1/9$ gives the
claimed trace-distance bound for $J\le cD/t^2$.
\end{proof}

\section{Bounded dimensions case}\label{app:bounded-dimensions}

In this appendix we remove the restriction $d_A\ge d_0$ in the
small-separation regime by embedding the classical two-by-two
independence instance used by \citet[Section 3.1.1]{diakonikolas2016approach}
as commuting two-qubit states.

Let $2\le d_B\le d_A<d_0$ and $0<\eps_H\le\eps_{H,0}$.
We choose two fixed known two-dimensional subspaces of $A$ and $B$ and use
their computational bases to define diagonal states with probabilities
\begin{equation}
p_0(i,j)=\frac14,\qquad
p_\delta(i,j)=\frac14\bigl(1+\delta(-1)^{i+j}\bigr),
\qquad i,j\in\{0,1\},\quad 0\le \delta\le\frac12.
\end{equation}
We extend both states by zero outside these subspaces. Notice that $p_0$ is 
a product state. The squared
Hellinger separation is
\begin{equation}\label{eq:binary-hellinger-gap}
h(\delta):=\HH(p_\delta,p_0)=2-\sqrt{1+\delta}-\sqrt{1-\delta}\ge\tfrac14\delta^2.
\end{equation}
We set $\delta=2\sqrt{\eps_H}\le1/2$, so the alternative satisfies the Hellinger
promise.

These hypotheses remain hard for arbitrary collective
measurements. Their classical $\chi^2$-divergence is
\begin{equation}
\chi^2(p_\delta\Vert p_0)
:=\sum_{i,j}\frac{(p_\delta(i,j)-p_0(i,j))^2}{p_0(i,j)}=\delta^2.
\end{equation}
Tensorization and the Cauchy--Schwarz inequality yield
\begin{align}
1+\chi^2(p_\delta^{\otimes n}\Vert p_0^{\otimes n})
&=\left(\sum_{i,j}\frac{p_\delta(i,j)^2}{p_0(i,j)}\right)^n
=(1+\delta^2)^n\le e^{n\delta^2},\notag\\
\td(p_\delta^{\otimes n},p_0^{\otimes n})
&\le\tfrac12\sqrt{e^{4n\eps_H}-1}.
\label{eq:binary-testing-distance}
\end{align}
For $n\le1/(32\eps_H)$ 
\[
\td(p_\delta^{\otimes n},p_0^{\otimes n}) 
\le\tfrac12\sqrt{e^{4n\eps_H}-1} < \frac13.
\]
The Helstrom criterion \eqref{eq:helstrom} thus gives
$N_H(d_A,d_B,\eps_H)\ge1/(32\eps_H)$.
Since $d_B\le d_A<d_0$,
\begin{equation}
\min\left\{\frac{d_A^{3/2}\sqrt{d_B}}{\eps_H},
            \frac{d_A d_B}{\eps_H^2}\right\}
\le\frac{d_0^2}{\eps_H}.
\end{equation}
Consequently \eqref{eq:h-lower} holds
with $c = 1/(32d_0^2)$ for $d_A, d_B < d_0$. 

\section{Large separation case}
\label{app:constant-gap}

To extend the lower bound to the regime
$\eps_{H,0}<\eps_H\le1$, we construct an ensemble of states
with squared Hellinger distance one from the product of their
marginals and show that distinguishing this ensemble from
the maximally mixed state requires $\Omega(d_A d_B)$ copies.

\paragraph{Construction and the Hellinger promise.}

Assume first that $d_A$ and $d_B$ are even, and factor
the two systems as
\[
A=\C^2\otimes\C^{d_A/2},
\qquad
B=\C^2\otimes\C^{d_B/2}.
\]
Define
\begin{equation}\label{eq:bell-projector}
\ket\Phi=\frac{\ket{00}+\ket{11}}{\sqrt2},
\qquad
P=\ket\Phi\bra\Phi\otimes I_{d_A/2}\otimes I_{d_B/2},
\qquad
\rho_*=\frac{4P}{d_A d_B},
\end{equation}
where $P$ acts as the Bell projector on the two qubit
factors, with the registers restored to their original
ordering.
Since $\rank P=d_A d_B/4$ and the marginals of the Bell
state are maximally mixed, $\rho_*$ is a density matrix
with marginals
\[
 (\rho_*)_A=\frac{I_A}{d_A},
 \qquad
 (\rho_*)_B=\frac{I_B}{d_B}.
\]

We construct the alternative ensemble by drawing independent
Haar-random unitaries $U_A\in U(d_A)$ and $U_B\in U(d_B)$
and setting
\[
 \rho_U=(U_A\otimes U_B)\rho_*
        (U_A^\dagger\otimes U_B^\dagger),
 \qquad U=(U_A,U_B).
\]
Local unitary conjugations preserve the maximally mixed
marginals, so the product of the marginals of every
alternative is the same state
\[
 \rho_0=\frac{I_{AB}}{d_A d_B},
\]
which we take as the null hypothesis.

By unitary invariance of the Hellinger distance and
since $\sqrt{\rho_*}=2P/\sqrt{d_A d_B}$, we get
\begin{align}
\HH(\rho_U,(\rho_U)_A\otimes(\rho_U)_B)
&=\HH(\rho_*,\rho_0)\notag\\
&=2-2\Tr(\sqrt{\rho_*}\sqrt{\rho_0})\notag\\
&=2-\frac{4}{d_A d_B}\Tr P
=1.
\label{eq:bell-gap}
\end{align}
Thus every state in the alternative ensemble satisfies
the promise on the separation in the squared Hellinger
distance.

\paragraph{Indistinguishability via the overlap.}

Let
\[
M_1^{(n)}=\E_U\rho_U^{\otimes n},
\qquad
M_0^{(n)}=\rho_0^{\otimes n}
\]
be the averaged $n$-copy states under the two hypotheses.
We apply the quantum Ingster--Suslina method of
\cite{odonnell2026instanceoptimal}, as in
\cref{app:haar-signal-hardness}.
Since $M_0^{(n)}$ is maximally mixed,
\begin{align}
 \td(M_0^{(n)},M_1^{(n)})
 &\le\frac12
 \sqrt{(d_A d_B)^n
       \Tr[(M_1^{(n)}-M_0^{(n)})^2]}
 \notag\\
 &=\frac12
 \sqrt{\chi^2(M_1^{(n)}\Vert M_0^{(n)})}.
\end{align}

Writing
\[
 H_U=d_A d_B\rho_U-I_{AB},
 \qquad
 Z=\Tr(H_UH_{U'}),
\]
where $U$ and $U'$ are independent draws from the
alternative ensemble, we obtain
\begin{align}
1+\chi^2(M_1^{(n)}\Vert M_0^{(n)})
&=(d_A d_B)^n\Tr[(M_1^{(n)})^2]\notag\\
&=\E_{U,U'}\left[
\left(d_A d_B\Tr(\rho_U\rho_{U'})\right)^n
\right]\notag\\
&=\E_{U,U'}\left[
\left(1+\frac{Z}{d_A d_B}\right)^n
\right].
\label{eq:endpoint-chi}
\end{align}
To establish indistinguishability up to $c d_A d_B$
copies for a sufficiently small universal constant $c>0$,
it suffices to show that
\begin{equation}\label{eq:endpoint-overlap-moments}
\E Z=0,
\qquad
\E|Z|^k\le k!K^k,
\quad k\ge2,
\end{equation}
for a universal constant $K>0$.
We establish these bounds by exploiting the tensor-product
structure of the Bell projector.

\paragraph{Bounding the overlap moments.}

Let $\sigma_1,\sigma_2,\sigma_3$ denote the Pauli matrices
$X,Y,Z$, respectively, and set $e_1=e_3=1$ and $e_2=-1$.
Define
\[
A_i=\sigma_i\otimes I_{d_A/2},
\qquad
B_i=\sigma_i\otimes I_{d_B/2}.
\]
The Pauli decomposition of the Bell projector gives
\begin{equation}\label{eq:pauli-expansion}
H_U
=
\sum_{i=1}^3 e_i
(U_AA_iU_A^\dagger)\otimes
(U_BB_iU_B^\dagger).
\end{equation}
The operators $A_i$ and $B_i$ are traceless and have unit
operator norm.

Define the relative unitaries
\[
W_A=U_A^\dagger U_A',
\qquad
W_B=U_B^\dagger U_B',
\]
which are independent Haar-random unitaries.
Expanding the overlap using \eqref{eq:pauli-expansion},
we get
\begin{equation}\label{eq:endpoint-overlap}
Z = \sum_{i,j=1}^3 e_ie_jX_{ij}Y_{ij},
\end{equation}
where
\[
X_{ij}=\Tr(A_iW_AA_jW_A^\dagger),
\qquad
Y_{ij}=\Tr(B_iW_BB_jW_B^\dagger).
\]
Thus the global overlap is a sum of products of
independent local Haar overlaps.

By tracelessness and Haar invariance,
\[
\E X_{ij}=\E Y_{ij}=0.
\]
Furthermore, using $\norm{A_i}_2=\sqrt{d_A}$ and
$\norm{A_j}_\infty=1$, we have
\begin{align}
 &\abs{\Tr[A_i(WA_jW^\dagger-W'A_jW'^\dagger)]}
 \notag\\
 &\qquad\le
 \norm{A_i}_2
 \norm{WA_jW^\dagger-W'A_jW'^\dagger}_2
 \notag\\
 &\qquad\le2\sqrt{d_A}\norm{W-W'}_2.
\end{align}
Hence $X_{ij}$ is $2\sqrt{d_A}$-Lipschitz with respect
to the Hilbert--Schmidt metric on $U(d_A)$, and,
analogously, $Y_{ij}$ is $2\sqrt{d_B}$-Lipschitz on
$U(d_B)$.

By the Haar concentration bound
\eqref{eq:haar-concentration}, the local overlaps are
subgaussian with dimension-independent constants.
In particular, their moments satisfy
\[
 (\E|X_{ij}|^k)^{1/k}\le C_1\sqrt{k},
 \qquad
 (\E|Y_{ij}|^k)^{1/k}\le C_1\sqrt{k},
 \qquad k\ge1,
\]
for a universal constant $C_1>0$.

By independence of $W_A$ and $W_B$,
\[
 \E[X_{ij}Y_{ij}]=0,
 \qquad
 (\E|X_{ij}Y_{ij}|^k)^{1/k}
 \le C_1^2 k.
\]
Consequently, by \eqref{eq:endpoint-overlap} and the
triangle inequality in $L^k$,
\[
 \E Z=0,
 \qquad
 (\E|Z|^k)^{1/k}
 \le\sum_{i,j=1}^3
     (\E|X_{ij}Y_{ij}|^k)^{1/k}
 \le9C_1^2 k.
\]
Using $k!\ge(k/e)^k$, we obtain
\[
 \E|Z|^k\le k!K^k
\]
for a universal constant $K>0$, establishing
\eqref{eq:endpoint-overlap-moments}.

\paragraph{Completing the indistinguishability argument.}

Expanding \eqref{eq:endpoint-chi} by the binomial theorem
and applying \eqref{eq:endpoint-overlap-moments}, we obtain
\begin{align}
 \chi^2(M_1^{(n)}\Vert M_0^{(n)})
 &=\sum_{k=2}^n\binom nk
       \frac{\E Z^k}{(d_A d_B)^k}
 \notag\\
 &\le\sum_{k=2}^n\binom nk
       \frac{k!K^k}{(d_A d_B)^k}
 \notag\\
 &\le\sum_{k=2}^n
       \left(\frac{Kn}{d_A d_B}\right)^k.
\end{align}
For $Kn/(d_A d_B)\le1/2$, the geometric series gives
\[
 \chi^2(M_1^{(n)}\Vert M_0^{(n)})
 \le2\left(\frac{Kn}{d_A d_B}\right)^2.
\]
Therefore,
\begin{equation}\label{eq:endpoint-distance}
 \td(M_0^{(n)},M_1^{(n)})
 \le\frac{Kn}{\sqrt2\,d_A d_B}.
\end{equation}
Taking $n\le c_3d_A d_B$ for a sufficiently small
universal constant $c_3>0$ makes the trace distance
strictly smaller than $1/3$.
By \eqref{eq:helstrom}, distinguishing the two hypotheses
requires $\Omega(d_A d_B)$ copies.

For arbitrary local dimensions, we embed the construction
into fixed subspaces of dimensions
$2\lfloor d_A/2\rfloor$ and $2\lfloor d_B/2\rfloor$.
This preserves the product structure of the null state
and the Hellinger gap of the alternatives, and changes
the dimension dependence only by a constant factor.

Finally, since $\eps_{H,0}$ is an absolute constant,
\[
\min\left\{
\frac{d_A^{3/2}\sqrt{d_B}}{\eps_H},
\frac{d_A d_B}{\eps_H^2}
\right\}
\le\frac{d_A d_B}{\eps_{H,0}^2}
=O(d_A d_B)
\]
throughout the remaining regime $\eps_{H,0}<\eps_H\le1$.
The lower bound for $\eps_H = 1$ therefore implies
\eqref{eq:h-lower} in this regime, completing the proof
of \cref{thm:lower}.

\end{document}